# DECIPHER: A Modular Pipeline for Quantifiable Spectral Unmixing in Vibrational Hyperspectral Imaging

## Author Information

Mark Cherepashensky [a,*]
Guangrui Ding [a,*]
Chinmayee Vallabh Prabhu Dessai [b]
Dingcheng Sun [b]
Le Wang [a]
Mingsheng Li [a]
Qing Xia [a]
Ji-Xin Cheng [a,b,#]
Haonan Lin [c,#]

*a - Department of Electrical & Computer Engineering, Boston University, Boston, MA, USA, Photonics Center, Boston University, Boston, MA, USA*
*b - Department of Biomedical Engineering, Boston University, Boston, MA, USA*
*c - The Wallace H. Coulter Department of Biomedical Engineering, Georgia Institute of Technology & Emory University, Atlanta, GA, USA*
** - Co-first Authors*
*[#] - Corresponding Authors*

# Abstract

Vibrational hyperspectral imaging techniques, such as hyperspectral coherent Raman scattering and vibrational photothermal imaging, provide spatially resolved spectra that reveal the biochemical organization of living systems. However, quantitatively extracting chemical information from raw hyperspectral data remains difficult due to noise, spectral crosstalk, and the lack of standardized analytical frameworks. We present Denoising Elements, Clearing Interference, and Processing Hyperspectral Endmembers for Research (DECIPHER), a modular, scripting-based pipeline for quantifiable spectral unmixing in vibrational hyperspectral imaging. By integrating recent advances in chemical imaging analysis, DECIPHER removes noise and background, identifies basis spectra of target molecules, and unmixes hyperspectral images into quantitative concentration maps. The protocol includes representative examples for stimulated Raman scattering (SRS), coherent anti-Stokes Raman scattering (CARS), and mid-infrared photothermal (MIP) imaging, illustrating its broad applicability across vibrational imaging modalities and sample types. Step-by-step operation, parameter optimization, and troubleshooting are provided for each step. DECIPHER establishes an accessible workflow for analyzing vibrational hyperspectral imaging data, enabling reproducible, quantifiable, and comparable chemical mapping. All procedures are open access on GitHub with multi-platform support, including MATLAB and Python. DECIPHER is particularly suited for researchers in biophotonics, analytical chemistry, and bioengineering who develop or use vibrational hyperspectral imaging and seek robust workflows to extract chemical information.

# Key Points

DECIPHER is a modular software package for vibrational hyperspectral image enhancement and analysis.

# Key References

# Introduction

Advanced vibrational imaging technologies, such as coherent anti-Stokes Raman scattering (CARS), stimulated Raman scattering (SRS), and mid-infrared photothermal (MIP) imaging, provide label-free, nondestructive analysis of chemical compositions at sub-second frame rate, sub-micron resolution, and sub-millimolar sensitivity (**Fig. 1a**)[1-4]. To resolve chemicals with overlapped peaks, vibrational hyperspectral imaging (VHI) methods have been developed to provide pixel-wise spectra across a wide range of wavenumbers. The abundant spatial-spectral information holds the potential to provide comprehensive knowledge on the composition, distribution, and dynamics of multiple molecules in a complex microsystem. These technologies have been widely used in clinical, biological, and materials science, such as mapping of glioblastoma subtypes[5], rapid antimicrobial susceptibility testing[6], identifying hypomethylating agents to improve chemotherapy efficacy[7], visualization of DNA during mitosis[8], and detecting micro- and nanoplastics in drinking water[9].

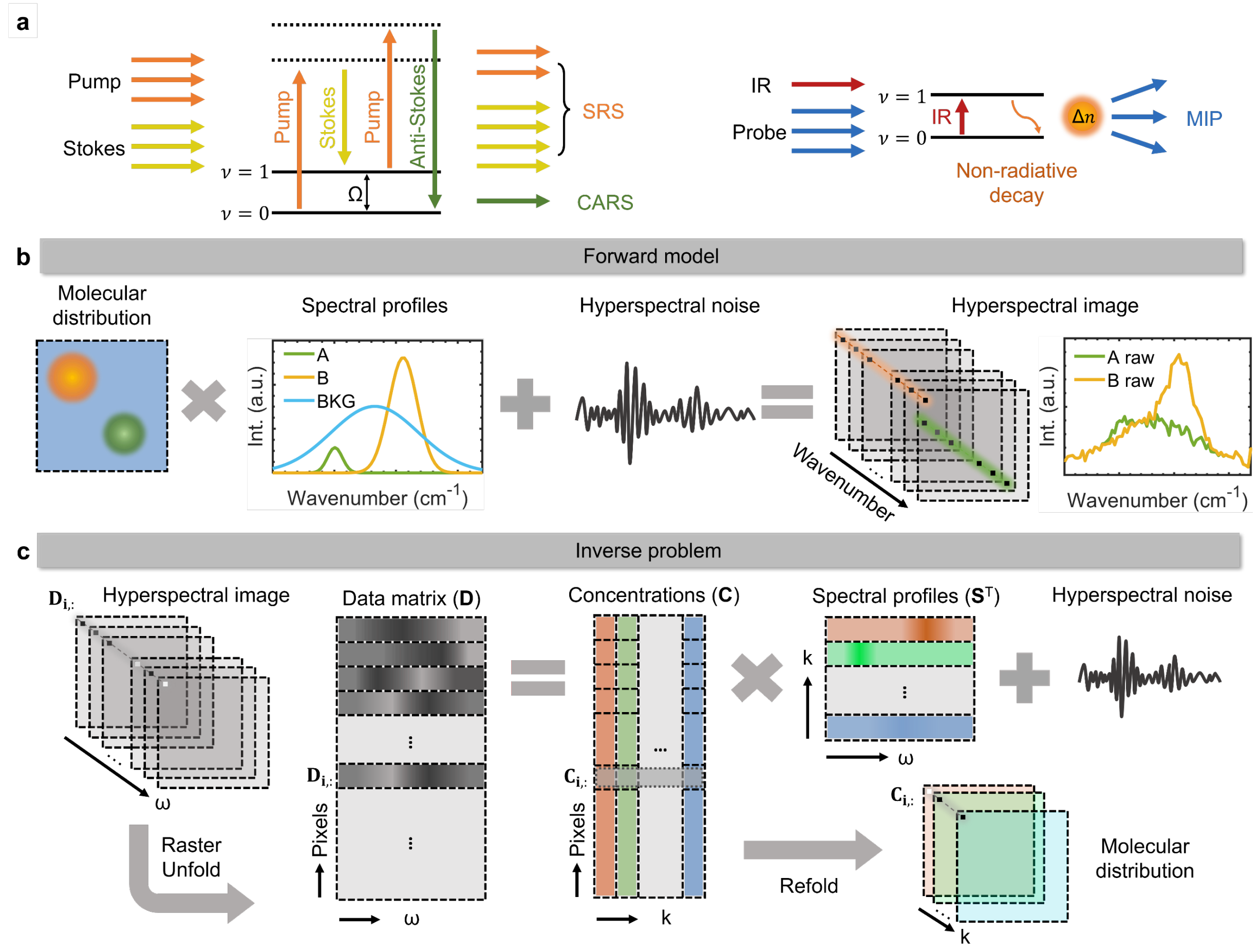

**Figure 1. Overview of vibrational hyperspectral imaging (VHI) and spectral unmixing**. (a) Principle of coherent Raman scattering, including stimulated Raman scattering (SRS), coherent anti-Stokes Raman scattering, and mid-infrared photothermal imaging. (b) Forward model for hyperspectral image formation. (c) Inverse problem for uncovering molecular distribution via spectral unmixing.

One of the fundamental challenges in utilizing VHI is the difficulty of quantifying and visualizing the chemical information from the high-dimensional hyperspectral datasets. Because most molecules have multiplexed and overlapped spectra, it is inaccurate to interpret their concentrations from single frames[10-14]. Therefore, algorithms that can extract the spectra of target molecules and unmix the hyperspectral image into concentration maps are necessary to quantitatively visualize the distribution of multiple molecules in biological and material samples[15]. Noise and background in VHI deteriorate the fidelity of the raw image, which further challenges the robustness of quantifiable spectral unmixing. On one hand, noise limits the system’s ability to spatially resolve the distribution of molecules and spectrally identify signature peaks. On the other hand, various backgrounds, including the non-resonant background (NRB) for CARS[16, 17], non-Raman pump-probe background for SRS[18, 19], and water absorption background for MIP[3, 20], spectrally distort the vibrational peaks, which impacts the identification and quantification of target molecules. Therefore, it is necessary to apply denoising and background suppression algorithms to enhance the signal-to-noise ratio (SNR) and signal-to-background ratio (SBR) of VHI for robust downstream spectral data mining[21]. These steps are often performed in an ad-hoc manner, leading to variability in analysis outcomes and limiting reproducibility across studies. To achieve more consistent, quantitative, and reproducible extraction of chemical information from VHI data, a protocol is required to streamline major procedures in VHI image processing into a staged, unified workflow.

To address these challenges, we introduce Denoising Elements, Clearing Interference, and Processing Hyperspectral Endmembers for Research (DECIPHER), a modular computational pipeline that incorporates hyperspectral image denoising, background removal, endmember basis spectra identification, and spectral unmixing as streamlined and customizable modules to generate interpretable concentration maps of target molecules from noisy and distorted VHI datasets. DECIPHER is developed to incorporate tailored computational packages for CARS, SRS, or MIP, each having distinct noise, background, or compositional characteristics. In addition to this framework-level contribution, DECIPHER incorporates a new spectral unmixing strategy that adjusts the spectral unmixing basis on-the-fly to improve robustness and chemical interpretability. This protocol is designed for experimentalists developing or applying VHI who require standardized, quantitative, and reproducible workflows to extract chemical information from biological and material samples. A glossary is provided in **Supplemental Table 1** to highlight key terminology.

DECIPHER establishes a unified workflow for reproducible, quantitative, and comparable chemical mapping for VHI. First, reproducibility is supported by the standardized, step-by-step implementation of preprocessing, background correction, spectral reference identification, and unmixing procedures, together with explicit parameter-optimization guidance and troubleshooting criteria. Second, quantitative analysis is supported by the use of physically interpretable linear spectral models, sparsity-constrained unmixing, non-negativity constraints, and reconstruction-residual analysis to generate chemically interpretable concentration maps. Third, comparability is supported by quantitative output metrics and consistent parameter settings during batch processing, which allow multiple datasets to be analyzed under the same computational criteria.

## Development of the Protocol

Although various hyperspectral image enhancement and data mining algorithms have been developed over the past decade[21-24], a comprehensive forward model to depict the formation from molecular concentrations to hyperspectral images remains lacking. Users of VHI systems may find difficulties in selecting, streamlining, and tuning the algorithms for optimal spectral unmixing. Here, “optimal” refers to dataset-specific parameter settings that balance reconstruction accuracy, sparsity, convergence stability, and chemical interpretability, as assessed by residual maps, spectral fitting metrics, convergence traces, and the physical plausibility of the recovered concentration maps. The development of DECIPHER was initiated by our effort to unify the image formation model of all VHI modalities and to provide a universal framework to solve the inverse problem. Despite the differences in physical principles and instrumentation, all VHI modalities can be described by the same forward model that connects the underlying molecular distributions with raw hyperspectral images. As shown in **Fig. 1b**, molecules (e.g., A and B) with different spectra are measured by a specific VHI system to generate three-dimensional hyperspectral images. Background, which is distributed across the field of view, is mixed with the molecular signals during acquisition. The mixed signal is then added with hyperspectral noise with unique spatial and spectral properties to produce the experimental hyperspectral image.

With the forward model of VHI image formation established, the goal of the present protocol is to inversely identify the molecular species and generate the concentration maps from the raw hyperspectral data (**Fig. 1c**). The inverse problem is based on the mathematical model of low-rank, non-negative matrix factorization[25]. For mathematical simplicity, the 3D hyperspectral image stack is raster unfolded into a 2D data matrix $\mathbf{D}$**,** in which each row in $\mathbf{D}$ contains the raw spectrum at a specific pixel. The matrix is mathematically low rank, meaning that the number of distinct species is fewer than the number of spectral frames. Thus, the data matrix can be factorized into the multiplication of two lower-rank matrices, namely the basis spectra of target molecules ($\mathbf{S}$) and the concentration matrix ($\mathbf{C}$), together with measurement noise. Each spectrum (e.g., $\mathbf{D}_{i,:}$) in the raw image is therefore a linear combination of all the basis spectra with pixel concentrations ($\mathbf{C}_{i,:}$). The refolded concentration matrix provides a multi-color image quantitatively depicting the distribution of all molecules.

As suggested by the forward model and inverse problem in **Fig. 1**, accurately mapping the molecular concentration depends on not only the spectral unmixing regression, but also on the levels of noise and background, as well as the accuracy of the regression basis (i.e., spectra of target molecules). DECIPHER is designed to take into account all these major factors to enable robust spectral unmixing in VHI. As shown in **Fig. 2,** DECIPHER is pipelined into four major stages, namely hyperspectral image denoising and artifact correction, background removal, basis spectra identification, and spectral unmixing. We focus on three VHI modalities, including SRS, CARS, and MIP, and provide each a tailored processing flowchart. The first two stages aim at enhancing VHI image quality, while the last two stages focus on extracting the spectral and spatial information of target molecules. For each stage, we include a list of state-of-the-art algorithms that best fit a specific VHI imaging modality and the data mining goal from the users. For the remainder of the section, we introduce the major stages in DECIPHER and the algorithms developed for the tasks in each stage.

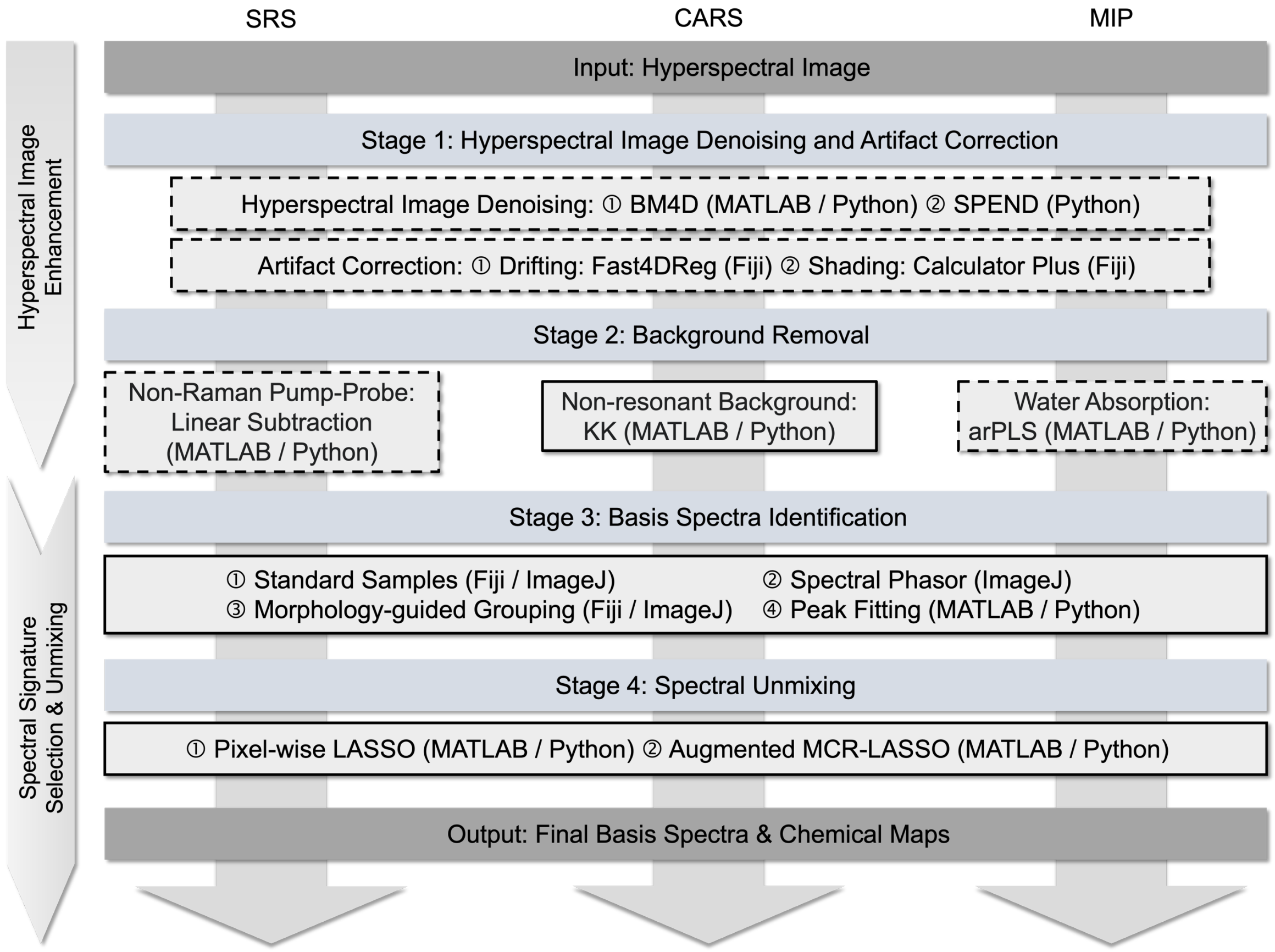

**Figure 2. Overview of the DECIPHER workflow**. Three representative workflows are shown for SRS, CARS, and MIP hyperspectral image unmixing. The workflow is organized into four stages: image denoising and artifact correction, background removal, basis spectra identification, and spectral unmixing. Dashed boxes indicate optional or data-dependent steps, whereas solid boxes indicate standard workflow components.

In the first stage, for hyperspectral image denoising, DECIPHER provides two options, including block-matching and 4D filtering (BM4D)[26] and Self-permutation Noise2Noise Denoiser (SPEND)[27]. They do not require clean targets to function and represent state-of-the-art denoising methods in statistical machine learning and deep learning. Users can choose the appropriate method depending on the time budget and noise levels. SNR critically impacts the system’s ability to detect signals from noise and deliver quantifiable information. This is especially critical for VHI since the spectral peaks are inherently weak in many scenarios (e.g., peaks in the Raman fingerprint window). Furthermore, complexities in the signal generation and extraction in VHI lead to non-independent, non-uniform noise properties, making it more difficult to remove than the standard independent, identically distributed (i.i.d.) Gaussian noise[27, 28]. Many denoising algorithms have been developed to suppress VHI noise, which can be categorized into statistical machine learning-based or deep learning-based. Statistical machine learning-based algorithms rely on the design of prior models that encapsulate the spatial and spectral properties of the target objects. A series of algorithms have been proposed for 3D image denoising, which can be translated into VHI denoising. Principal component analysis (PCA) with wavelet shrinkage has been proposed to suppress low-energy 3D noise while maintaining the spectral information[29]. Spectral total variation (STV) uses adjacent pixel continuity along the spatial and spectral domains to account for spectral noise variation and reduces spectral domain denoising artifacts[30]. BM4D[26] takes advantage of the repeating 3D structures in the target object, such that the non-local yet similar features can be joined as a 4D block to improve the feature recognition ability against noise. Deep learning denoising has gained much popularity due to its superior performance and mathematical simplicity[31]. Supervised deep learning denoisers, which use high and low SNR image pairs for training, directly learn the noise properties and image priors from the data, and have outperformed statistical learning methods[32, 33]. To overcome the need for high-SNR training data, which is often difficult to acquire, self-supervised deep learning denoising for VHI, termed SPEND, has been developed by the Cheng group[27]. To generate training data, SPEND shuffles adjacent spectral frames of a noisy target image to generate a replicate with preserved object features and randomized noise. The noisy image pairs can train a 3D U-Net similar to the case of Noise2Noise[34]. The network learns the sophisticated noise statistics and image priors without explicit modeling, and after training, can directly be used to denoise the input image. Without requiring high-SNR training data or explicit noise modeling, SPEND significantly enhances accessibility while still outperforming unsupervised statistical learning methods, as shown in ref [27].

In the second stage, DECIPHER offers several domain-specific algorithms to suppress spectral backgrounds, including linear subtraction for SRS, Kramers-Kronig (KK) for CARS, and asymmetric reweighted penalized least squares (arPLS) for MIP. Parasitic spectral background is one of the major bottlenecks limiting the sensitivity and specificity in vibrational imaging. The origins of background vary in different modalities, and different tools are required for background removal. In CARS microscopy, both the real and imaginary parts of the third-order susceptibility are measured, with the former contributing to the so-called NRB[4]. NRB does not contain vibrational information and perturbs the line shape of the vibrational Raman spectrum in the imaginary part. To overcome NRB, the KK phase retrieval method has been developed[16, 35]. KK inputs the spectra of pure NRB and CARS, then uses the established analytical relationship between the real and imaginary parts of the susceptibility to remove the NRB contribution. Deep learning-based NRB removal has also been developed in recent years, which instead requires raw and clean CARS spectra as the training data to remove background[36, 37]. SRS microscopy was initially developed to address NRB distortion by measuring only the imaginary part of the third-order susceptibility. Therefore, SRS suffers less from the background than CARS[38]. However, for weaker SRS signals, various non-Raman pump-probe backgrounds, including two-color two-photon absorption, photothermal lensing, transient absorption, and cross-phase modulation, can disturb the spectral fidelity of SRS. These backgrounds all have much broader spectral linewidth than SRS[18, 19] and can be reduced on the instrumentation side by improving the spectral resolution[28, 39] or using spectral frequency modulation[18, 19, 40, 41]. For MIP microscopy in an aqueous environment, water absorption background often distorts the spectra of target molecules[20]. Inhomogeneous light scattering induces local changes of the background, further complicating the interpretation and quantification of the target molecular distribution. We applied arPLS peak fitting[42] to fit peaks of target molecules from the inhomogeneous absorption and scattering backgrounds. In this protocol, multiple background removal algorithms are included to handle different VHI modalities. For CARS, the KK algorithm is used to analytically remove the NRB and correct for the dispersive line shape in the raw data. For SRS, the background is removed through linear subtraction. For MIP, arPLS peak fitting is performed pixel-by-pixel to remove the inhomogeneous background.

In the third stage, DECIPHER implements four different methods, both supervised and unsupervised, to identify and extract the basis spectra of target molecules. Identifying the basis spectra (i.e., **S** in **Fig. 1c**) is an essential step prior to spectral unmixing. Analogous to the measurement operator in computational imaging[43], the basis spectra directly impact the data fidelity fitting error and the interpretability of the unmixing results. Several strategies have been proposed to obtain or extract spectral references. For certain applications, users have prior knowledge of the composition of the subject, allowing spectral references to be acquired by directly measuring the standard samples. Such prior knowledge may originate from other modalities, such as mass spectrometry[44], or from literature reports[45]. Spectra of these standard chemicals can be applied for supervised spectral unmixing[46] of the target subject if the same measurement system is used. In addition, prior knowledge of the morphology and distribution of cellular compartments can be used to group areas of interest and generate organelle-specific spectral profiles[47]. Basis spectra can be obtained by directly analyzing the hyperspectral dataset to identify the “purest” endmembers that best represent all other spectra through linear combinations. Because of the high dimensionality and large volume of spectral data, dimensionality reduction is often performed to facilitate endmember identification. Common approaches include principal component analysis (PCA)[48] and spectral phasor[49], both of which project spectral data into two- or three-dimensional spaces to facilitate downstream basis spectra extraction via clustering analysis.

In the final stage, DECIPHER provides pixel-wise least absolute shrinkage and selection operator (LASSO)[33, 45] and augmented multivariate curve resolution (MCR)-LASSO as two options for spectral unmixing, depending on whether the input basis spectra require further optimization. Given the basis spectra (**S**), one straightforward method is to apply least squares (LS) fitting[8] to decompose the spectrum in the $i^{th}$ pixel ($\mathbf{D}_{i,:}$) into the concentrations ($\mathbf{C}_{i,:}$). However, when the spectra of target molecules are highly overlapped, LS might lead to unmixing crosstalk. Inspired by the heterogeneous and compartmentalized nature of biomolecules in cells and tissues, we added an L1-norm sparsity constraint on the pixel-wise concentration vector ($\mathbf{C}_{i,:}$) to promote fewer non-zero concentrations at each pixel[33, 45]. The algorithm, termed pixel-wise LASSO, significantly improves the robustness of VHI spectral unmixing against crosstalk. Details of the algorithm can be found in **Supplemental Note 1.** Another challenge with spectral unmixing is the mismatch between the initial guess of the spectral references and the optimal spectra, which could be caused by the discrepancy between the molecular spectra in different environments or the lack of insight into the molecular composition of the system. To overcome this challenge, algorithms that jointly solve for the basis spectra and concentrations (**S** and **C)** have been developed. Multivariate curve resolution (MCR) is a non-negative matrix factorization (NMF) algorithm that uses alternating least squares to solve two submatrices by fixing one matrix as the value from the previous iteration while solving for another until convergence[12]. Additional regularization terms to enforce spatial and spectral correlations or composition sparsity can be introduced to improve the unmixing results[50]. Other NMF algorithms include Factorization into Susceptibilities and Concentrations of Chemical Components ($FCS^3$)[51] and independent component analysis (ICA)[52], which use alternative optimization solvers in other domains.

Despite the variety of existing spectral unmixing methods, accurate decomposition remains challenging when the input basis spectra are not only spectrally overlapping but also exhibit discrepancies from the target system, resulting in systematic fitting errors. To address such cases, we introduce a new algorithm, termed augmented MCR-LASSO, into the spectral unmixing stage of DECIPHER. In brief, the algorithm uses the alternating least squares optimization, as used in MCR, to iteratively adjust the basis spectra for the pixel-wise LASSO concentration update. In particular, for standard MCR, because optimization is solely driven by minimizing the data fitting residuals, updates to the basis spectra can lead to nonphysical or difficult-to-explain spectra when the dataset is spectrally congested or suffers from low SNR/SBR. Rather than allowing unrestricted spectral updates, we reasoned that the initial basis spectra obtained through the approaches in the previous stage should require only moderate adjustments that remain close to the original inputs. To enforce this constraint, we incorporate a data augmentation strategy during the basis spectra update phase. Specifically, prior to performing alternating optimization, the input data matrix (**D** in **Fig. 1c**) is augmented by concatenating additional rows containing multiple replicates of the input basis spectra. By controlling the number of replicates in the augmentation matrix, the degree to which the updated basis spectra deviate from the initial inputs can be regulated. Together, these modifications enhance the stability, robustness and interpretability of the unmixing results. Detailed descriptions of the algorithm and its implementation are provided in the **Supplementary Note 2**.

## Overview of the Procedure

This section provides an overview of DECIPHER for quantitative spectral unmixing of VHI datasets. A graphical representation of the pipeline is presented in **Fig. 2**. As illustrated by the three parallel arrows in **Fig. 2**, we describe three modality-specific pipelines tailored for distinct VHI techniques, including SRS, CARS, and MIP. Each pipeline comprises four major stages: hyperspectral image denoising and artifact correction, background removal, basis spectra identification, and spectral unmixing. Steps highlighted by dashed boxes indicate optional procedures that may be skipped depending on experimental conditions and data quality, whereas steps highlighted by solid boxes denote required components of the workflow. The software dependencies associated with each algorithm are also indicated. A detailed description of DECIPHER, including installation instructions and a user guide, is provided in our GitHub repository and further elaborated in the following sections.

### Data formats and examples

DECIPHER processes hyperspectral images represented as three-dimensional data matrices. Common data structures for hyperspectral images include 8-, 16-, and 32-bit 3D TIFF image stacks (i.e., multi-page TIFF files), and 2D TXT image montages with full-precision double format. For quantifiable analysis, we recommend using full-precision TXT images to minimize systematic errors arising from quantization, truncation, or normalization.

To facilitate user familiarization with the protocol, we provide a diverse set of example datasets encompassing multi-scale biological samples acquired using various VHI modalities, including SRS, CARS, and MIP imaging of mammalian cells, *C. elegans*, and tissue specimens. In addition, an SRS dataset of polymer domains is included to demonstrate the applicability of the protocol in materials science. A summary of all example datasets is provided in **Supplementary Table 2**.

## Stage 1: Hyperspectral image denoising and artifact correction

In the first stage, DECIPHER introduces preprocessing steps to reduce noise and correct imaging artifacts, both of which can significantly affect the accuracy of downstream spectral analysis. This stage is optional and may be skipped when image quality is sufficiently high.

For image denoising, DECIPHER provides two options: BM4D and SPEND, both of which operate directly on noisy input images. BM4D is a statistical machine learning denoising algorithm that requires an estimate of the noise level, which can be specified manually or automatically estimated by the program. The noisy hyperspectral image, together with the estimated noise level, is then processed to generate a denoised output. In contrast, SPEND is a self-supervised deep learning–based denoising method that requires a training phase prior to inference. In SPEND, training data are first generated by permuting odd and even frames to create paired inputs, which are used to train a 3D U-Net denoising network. The trained model is subsequently applied to perform denoising on the noisy hyperspectral image.

The artifact correction module comprises two components: shading correction and frame-to-frame drift correction, both implemented in Fiji for ease of use. VHI modalities are primarily based on laser scanning, which can lead to vignetting due to imperfect scan lens or laser misalignment. Vignetting will result in on-sample power inhomogeneity and lead to systematic quantification errors. Shading correction is performed using Fiji’s pre-installed Calculator Plus plug-in, as detailed below, whereas drift correction is performed using the Fast4DReg plug-in.

## Stage 2: Background removal

The second stage of DECIPHER focuses on removing spectral background signals that are unrelated to the target species. Depending on the VHI modality (SRS, CARS, or MIP), DECIPHER incorporates modality-specific background removal algorithms, implemented in both MATLAB and Python.

For SRS, the non-Raman pump–probe background is additive, spatially uniform and typically weaker than the SRS signal. Accordingly, background correction is optional and is performed by estimating the background spectrum and applying linear subtraction. In CARS, the NRB is strong and significantly distorts the spectral lineshape, making background removal essential for accurate spectral unmixing. A Kramers–Kronig (KK) phase retrieval algorithm is applied on a pixel-by-pixel basis to correct for the NRB. For MIP, water absorption introduces a strong and broad background which is non-uniform due to scattering variability in the biological microenvironment. To address this, DECIPHER employs asymmetric reweighted penalized least squares (arPLS) fitting at each pixel to separate the narrowband vibrational signal from the broad and spatially varying background.

### Stage 3: Basis spectra identification

This stage identifies the basis spectra of target analytes. DECIPHER provides four complementary approaches to accommodate different scenarios. First, when prior knowledge of the analyte composition is available, basis spectra can be obtained by measuring pure chemical standards under the same experimental conditions. Second, spectral phasor analysis identifies spectrally similar groups directly from the hyperspectral image by performing phasor-based dimension reduction in the spectral domain, clustering phasor points, and mapping the resulting clusters back to real space. Third, when the chemical composition is unknown but spatial information about organelles is available, users can leverage morphological features to manually define regions of interest (ROIs) corresponding to specific organelles and compute averaged spectra for each component. Fourth, prior knowledge from vibrational spectroscopy can be incorporated to decompose ROI spectra from the third approach into combinations of characteristic vibrational modes, enabling detailed interpretation of vibrational peak contributions. The first three approaches can be implemented in Fiji / ImageJ, whereas the last method can be executed in MATLAB or Python.

### Stage 4: Spectral unmixing

In the final stage, DECIPHER decomposes the hyperspectral images, enhanced in Stages 1 and 2, into quantitative concentration maps of target molecules using the basis spectra identified in Stage 3. Two approaches are provided depending on whether the input basis spectra are fixed or require refinement: pixel-wise LASSO and augmented MCR-LASSO. For pixel-wise LASSO, users input the target data and corresponding basis spectra as matrices, specify sparsity levels for each component, and perform regression independently at each pixel to estimate concentration maps. Augmented MCR-LASSO follows a similar initialization procedure but extends the framework by incorporating two additional steps: data augmentation of the input spectral profiles to stabilize updates of the basis spectra, and alternating least squares (ALS) optimization to jointly refine both the target molecular spectra and concentration maps. Finally, outputs from either method are evaluated in terms of goodness of fit and interpretability, and exported in user-specified formats for downstream analysis. Both MATLAB and Python scripts are provided for each approach.

## Applications

DECIPHER is designed as a versatile platform for processing hyperspectral SRS, CARS, and MIP datasets across multi-scale biomedical applications. The algorithms integrated into DECIPHER have been successfully applied to discovery-driven biological research spanning multiple spatial scales, as well as to high-throughput, high-precision clinical diagnostics. Representative applications in SRS and CARS include biofuel production characterization[44], drug resistance screening at the single bacterial level[53], single-cell metabolic reprogramming in cancer cells[45], and label-free tissue histopathology[54]. In MIP, applications include chemical profiling of membrane layers in fungi[55], protein secondary structural alternation related to neurodegeneration[56], and whole-organism organellar biomarker discovery in aging[57]. Beyond these focused modalities, DECIPHER can be broadly applied to other hyperspectral imaging modalities, including hyperspectral fluorescence microscopy[58], overtone photothermal microscopy[13, 59], and stimulated Raman photothermal microscopy[60]. Modality-specific adjustments may be necessary when applying DECIPHER to other hyperspectral imaging systems. These adjustments may include modifying denoising, background correction, and artifact-removal steps according to the modality-specific noise statistics, background signals, and signal-generation mechanisms.

## Comparison with other methods

DECIPHER is, to our knowledge, the first computational framework that integrates and streamlines image enhancement and spectral unmixing algorithms for robust and quantitative extraction of chemical information in vibrational imaging. Alternative methods are summarized below.

For image enhancement, the key innovation of DECIPHER is the incorporation of SPEND for high-performance hyperspectral denoising. Previously reported statistical learning–based methods, such as spectral total variation (STV) and BM4D, require explicit noise characterization and typically assume independent noise statistics. Under conditions where noise statistics are well characterized and approximately independent, these methods can provide effective denoising with low computational overhead. Supervised deep learning denoising, such as SS-ResNet[33], can suppress non-independent noise but requires high-SNR training data that are difficult or impractical to obtain. In contrast, SPEND employs a self-supervised training strategy that eliminates the need for high-SNR reference data and effectively suppresses complex, non-independent noise patterns, thereby improving robustness in hyperspectral image denoising. However, this approach requires a dedicated training phase, which can be computationally time-consuming, and may require tuning of training parameters to achieve optimal noise suppression performance.

For spectral unmixing, DECIPHER employs pixel-wise LASSO and its extension, augmented MCR-LASSO, to generate quantitative concentration maps of target analytes. As discussed above, alternative unmixing approaches include LS fitting, MCR, and $FSC^3$. In scenarios where the VHI datasets exhibit high signal-to-noise ratio (SNR), minimal background interference, and well-characterized spectral signatures, LS and MCR can provide accurate results with low computational cost, minimal parameter tuning, and straightforward implementation. The key distinction of LASSO-based algorithms is the incorporation of sparsity regularization that constrains the number of major species contributing to each pixel, which reduces spectral crosstalk between species and suppresses noise or background influence. The sparsity condition holds for samples with heterogeneous and locally sparse molecular distributions, which are common in biological and material systems. Compared with traditional linear regression algorithms, LASSO-based methods incur higher computation cost and require careful hyperparameter tuning.

## Expertise needed to implement the protocol

Users are expected to have a working knowledge of vibrational spectroscopy and microscopic image processing using Fiji/ImageJ, as well as basic proficiency in Python and MATLAB for data handling and scripting to understand and execute all stages of the protocol. More advanced programming experience is recommended for users who wish to customize the workflow for specific applications. To facilitate implementation, DECIPHER provides scripts for each stage of the pipeline with detailed step-by-step instructions, including input/output file formats and parameter settings. In addition, multiple example datasets are provided to demonstrate and guide users through representative data processing workflows across different modalities and experimental scenarios.

## Limitations

Implementation of this protocol requires a working understanding of vibrational spectroscopy and basic familiarity with machine learning concepts, particularly for hyperparameter selection in LASSO-based unmixing and for critical evaluation of output results. Although default parameters and example workflows are provided, optimal performance may require user-guided tuning and validation.

The computational cost of the pipeline can be substantial, particularly when using advanced modules such as SPEND denoising and augmented MCR-LASSO. Processing time depends on dataset size and hardware resources, and may become a limiting factor for large-scale or high-throughput analyses.

The applicability of LASSO-based spectral unmixing relies on the assumption of spatially sparse molecular distributions. For homogeneous samples, such as homogeneous solutions or bulk spectroscopy measurements, this sparsity assumption does not hold, and LASSO-based methods could introduce systematic bias.

# Materials

## Hardware

While designed to be marginally intensive on standard computing systems, the hardware requirements presented are at a minimum what has been found necessary to run typical datasets (20 images of 400x400x100). Lower specifications can be utilized but will experience significant speed reductions, while more advanced systems will see improvements in performance.

Three different computers were used throughout the testing of the protocol. Deep learning denoising was implemented with a GPU installed.

1. PC Desktop. Operating system: Windows 11; CPU: Intel Core i5-8600K; RAM: 16 GB.
2. Mac laptop. Operating system: macOS Sequoia; CPU: Apple M4 Pro; RAM: 24 GB.
3. Linux Desktop. Operating system: Ubuntu 20.04 LTS, CPU: Intel Core Ultra 9 285K; RAM: 64 GB. GPU: NVIDIA RTX 4090.

## Software

The software developed, hereafter referred to as DECIPHER (Denoising Elements, Clearing Interference, and Processing Hyperspectral Endmembers for Research), is freely available on the GitHub page: https://github.gatech.edu/Computational-Chemical-Imaging. Datasets for demonstration are available for download at FigShare Repository https://doi.org/10.6084/m9.figshare.31014862.

- MATLAB version 2023a or later*

**2023b or later includes ARM support and is encouraged for users using Apple Silicon devices*

- Python v3.7 or newer
- ImageJ (https://imagej.net/ij/download.html)

## MATLAB Packages

- Image Processing Toolbox
- Parallel Computing Toolbox
- Signal Processing Toolbox
- Statistics and Machine Learning Toolbox
- BM4D V4.2.5 for MATLAB or Python[61] (https://webpages.tuni.fi/foi/GCF-BM3D)

## Python Packages

- Anaconda
- Keras with TensorFlow as backend
- CUDA >= 11.0
- TensorFlow >= 2.4.0

## ImageJ/Fiji Packages

- Spectral phasor. Download it at the GitHub webpage at: https://github.gatech.edu/Computational-Chemical-Imaging
- Fast4DReg. Download link at: https://imagej.net/plugins/fast4dreg.

# Procedure

- **CRITICAL** Each of the four stages includes multiple data processing options optimized for different VHI modalities, experimental conditions, and data interpretation needs. Detailed instructions are provided for selecting the appropriate algorithms, tuning hyperparameters, and executing the corresponding scripts. The inputs and outputs of each stage are graphically illustrated in the **Expected Results** section.

## Stage 1: Hyperspectral image denoising and artifact correction

### 1. Hyperspectral image denoising

- **CRITICAL**. DECIPHER incorporates two algorithms for hyperspectral image denoising. The corresponding workflows are illustrated in **Fig. 3**. Users are advised to consider the following factors when selecting an appropriate denoising approach:
  - **Noise level and complexity**: BM4D assumes approximately Gaussian and independent noise statistics, whereas SPEND makes no prior assumptions about noise structure. SPEND is therefore better suited for images with high noise levels or complex, non-independent noise patterns.
  - **Time budget and sample size**: BM4D operates on individual images and requires no training phase, with a typical processing time of ~10 min per image. In contrast,

SPEND requires multiple images for network training (~1 h), but once trained, denoising inference for each image takes only a few seconds. SPEND is therefore advantageous for batch processing of large datasets.

- **Computing resource availability**: BM4D runs on CPUs and is available in both Python and MATLAB implementations. SPEND requires a GPU and is implemented in Python using TensorFlow as the backend.

### a. Option A: BM4D

**TIMING: ~ 10 min**

BM4D is a well-established statistical learning-based denoising algorithm[61] and has been widely used as a benchmark for evaluating newly developed denoising methods. Official BM4D implementations in both MATLAB and Python are available from the authors at the following website: https://webpages.tuni.fi/foi/GCF-BM3D. Below, we provide customized scripts and a step-by-step guide for applying BM4D to VHI datasets.

1) **Measure noise level**. Open the raw image in Fiji/ImageJ. Select *Analyze → Set Measurements* and ensure that **Standard deviation** is checked. Navigate to a spectral frame with strong signal intensity (e.g., near a characteristic peak) and use the rectangle selection tool to define a background region that is free of sample signal, spatially uniform, and sufficiently large (e.g., >100 total pixels). Avoid regions near edges or containing structured artifacts. Then select *Analyze → Measure* to obtain the noise level (reported as the standard deviation of pixel intensities). Repeat this measurement for multiple regions, if necessary, and use the average value for subsequent analysis.

2) **Open the main script.** Open the MATLAB script `main_hs_denoising.m` or the Python script `main_hs_denoising.py` in the corresponding development environment (MATLAB or Python).

- **CRITICAL** The script is organized into multiple sections that should be executed sequentially. In MATLAB, sections are separated by `%%`, use the **Run Section** command to execute each section step by step. In Python (e.g., Spyder IDE), sections are separated by `# %%`, use the **Run cell** command to execute each section in order. Ensure that sections are run sequentially to correctly initialize intermediate variables and follow the denoising workflow. Supported formats include 2D text image montages and 3D TIFF image stacks. Ensure that the number of frames matches the spectral dimension of the dataset.

   a) **Load file.** In `Section 1: Load Target Image`, specify data directory, file name, file type, and the number of frames in the hyperspectral dataset.

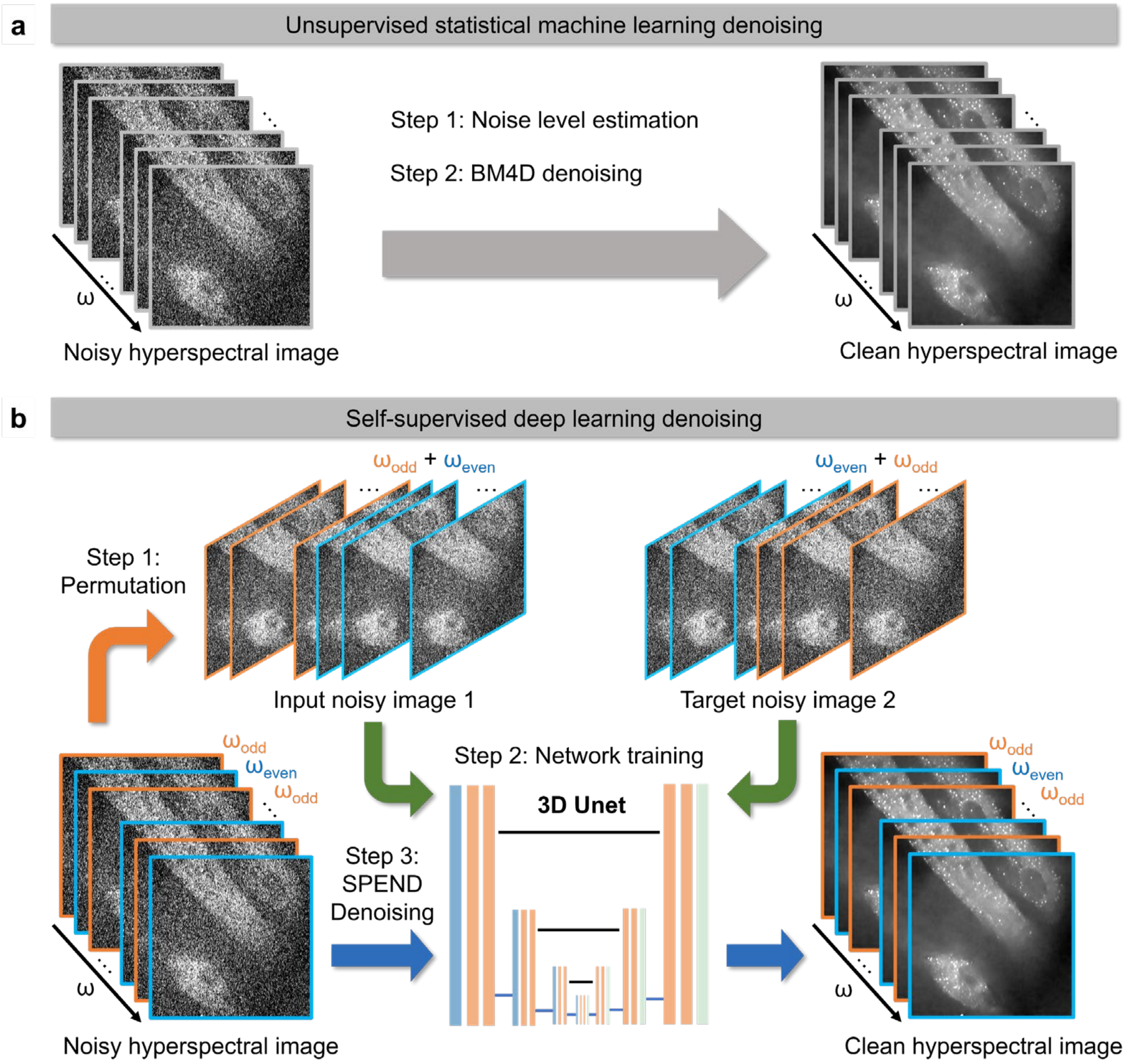

**Figure 3. Hyperspectral image denoising**. (a) Workflow for unsupervised, statistical learning image denoising by block-matching and 4D filtering (BM4D). (b) Workflow for self-supervised image denoising by self-permutation Noise2Noise denoiser (SPEND).

b) **Execute BM4D denoising.** In `Section 2: BM4D Denoising`, execute the BM4D main program. Input: noisy image stack (`y`); noise standard deviation (`std`). Output: denoised image (`hs_denoised`)

c) **Output the denoised image.** In `Section 3: Output`, save the denoised image as a 2D text image montage in double-precision format. By default, the output file name is appended with “`_denoised`”.

## Troubleshooting

For BM4D, common denoising failure modes and recommended corrective actions are listed below.

- **Denoised image has significant remaining noise**.
  **Possible reason**: The input noise level is underestimated.
  **Solution**: Increase the noise standard deviation (`std`) and repeat the denoising. Alternatively, the input image may have very low signal-to-noise ratio (SNR), in which case BM4D may be ineffective; consider using SPEND for improved performance.
- **Denoised image contains structured or patterned artifacts.**

**Possible reason**: The input noise level is overestimated or the noise deviates from independent (Gaussian-like) statistics.
**Solution**: Decrease the noise standard deviation (`std`) and repeat the denoising steps. If artifacts persist due to non-independent noise, consider using SPEND, which is better suited for complex noise patterns.

### b. Option B: SPEND

**TIMING: < 1 h**

- **CRITICAL:** SPEND is developed based on CSBDeep[32], a Python package based on TensorFlow and Keras that supports 3D U-Net models for volumetric image denoising. Before executing SPEND, ensure that the environment is properly configured so that the 3D denoising example in CSBDeep can run successfully.

SPEND denoising is implemented by sequential execution of four Python scripts: image permutation, training data generation, network training, and prediction.

1) **Create training images by permutation**. Run `0_datasplit_with_aug_choose.py` using noisy input data specified in `folder_path`. The script generates paired input–target images. Set `re_scale=True` to apply contrast normalization. The permutation axis is determined by correlation analysis of a data subset. The dataset is augmented fourfold by rotation and flipping.
2) **Generate training patches**. Run `1_datapre_SPEND.py` to extract image patches for training. Set `patch_size` and `n_patches_per_image` according to dataset characteristics and model requirements.
3) **Train the SPEND model**. Run `2_training_SPEND.py`. Configure key parameters (e.g., network depth, number of epochs, learning rate) within the script. Ensure consistency between input data dimensions and network architecture. Select parameters to balance underfitting and overfitting. Assign a unique model name for downstream use.
4) **Denoise using a trained SPEND network**. Run `3_Prediction_SPEND.py` to denoise raw images using the trained model. Specify the input directory (folder_name) and file name (`file_name`), and ensure the model name matches that defined during training. Save outputs to the `Results` directory.

### Troubleshooting

For SPEND, common denoising failure modes and recommended corrective actions are listed below.

- **Validation loss is significantly higher than training loss**.
  **Possible reason**: The model is overfitting due to a high learning rate, insufficient training data, or an overly complex network.
  **Solution**: Reduce the learning rate and repeat. Increase the training sample size (e.g., via spatial permutation). Alternatively, decrease the depth of the U-Net.
- **Spectral profiles are distorted after denoising**.
  **Possible reason**: The patch size along the wavenumber axis is too small, leading to loss of spectral information.
  **Solution**: Increase the patch size along the wavenumber axis and repeat.

## 2. Image drift and shading correction

- **CRITICAL**: Both operations are performed in Fiji, an extended version of ImageJ, to enable the required processing steps. This is because the plugin “Calculator Plus” is preinstalled, whereas “Fast4DReg” can be readily installed through the built-in plugin manager.

**TIMING < 5 min**

Due to hardware simplicity, most VHI datasets are acquired in a frame-by-frame manner, with a series of 2D images sequentially captured across wavenumbers. During acquisition, drift may occur owing to sample motion or stage instability, leading to spectral distortion and spatial artifacts in the resulting concentration maps. Drift can be assessed by scrolling through the image stack in ImageJ. DECIPHER employs the Fiji plugin Fast4DReg for drift correction[62].

Vignetting is another common artifact in laser-scanning microscopy, arising from imperfect scan optics or laser misalignment, and resulting in spatially inhomogeneous signal intensity that compromises quantitative analysis. DECIPHER employs the Fiji plugin Calculator Plus to correct shading artifacts. Procedures for VHI artifact correction are described below.

1) **Import the hyperspectral image into Fiji**.
   a) For a multi-page 3D TIFF file: Directly drag and drop the file into the main window.
   b) For a 2D TXT image montage file:
      i) Navigate to *File → Import → Text Image* and load the montage.
      ii) Determine the number of spectral frames from the montage dimensions.
      iii) Navigate to *Image → Stacks → Tools → Montage to Stack*.
      iv) In the *Stack Maker* window, for a horizontal montage, set *Images per row* to the number of spectral frames, *Images per column* to 1, and *Border width* to 0; for a vertical montage, switch the values for *Images per row* and *Images per column*.
2) **Estimate and correct drift**.
   a) Use the selection tools on the main menu of Fiji to choose foreground areas. Navigate to *Plugins → Fast4DReg → Legacy 2D* and select *Estimate Drift*.
   b) In the dialog window, set *Time averaging* and *Max expected drift* as needed. *Time averaging* (Default: 1) takes the adjacent frames to improve the robustness of drift estimation. Consider increasing this value if the input image suffers from low SNR. *Max expected drift* (Default: 0, no limit) controls the maximum pixel drifting values allowed between adjacent pixels.
   c) Set *Reference frame* to *previous frame (better for live)*.
   d) Check boxes *Show drift plot*, *Show drift table*, and *Apply drift-correction to dataset* to visualize and apply correction. See **Supplemental Fig. 1** for an example correction configuration for **Example Dataset 1**.

- **CRITICAL** Even subtle spatial drift can introduce artifacts in spectral unmixing. An example of chemical mapping distortion caused by drifting artifacts is shown in **Supplemental Fig. 2**.

3) **Perform shading correction**.
   a) Open a background image taken in an empty region. If unavailable, generate one by Gaussian blur (*Process → Filters → Gaussian Blur*) to the target image. Tune the blurring kernel until foreground features are removed.
   b) Use *Analyze → Measure* on the background image to obtain the mean intensity.
   c) Navigate to *Process → Calculator Plus*.
   d) Set parameters:
      i) *i1*: target image
      ii) *i2*: background image
      iii) *Operation*: *Divide (i1/i2)×k1+k2*
      iv) *k1*: Measured mean intensity
      v) *k2*: 0.

4) **Export the image**. Save the corrected 3D image stack as a 3D TIFF or 2D TXT image montage. To convert a 3D image stack to a horizontal montage, navigate to *Image → Stacks → Make Montage*, set *Columns* to the number of frames, and *Rows* to 1, and set *Scale factor* to 1.

### Troubleshooting

Common failure cases for artifacts correction are discussed below.

- **Drifting correction overcorrects drift.**
  **Possible reason:** The input image has low SNR, and *Max expected drift* set too high.
  **Solution:** Increase *Time Averaging*, reduce *Max expected drift*, and repeat. If the problem persists, denoise the raw image before performing drift correction.
- **Drifting correction insufficiently corrects drifts.**
  **Possible reason:** The input image has low SNR, adjacent frame averaging is too much, or *Max expected drift* set too low.
  **Solution:** Decrease *Time Averaging*, increase *Max expected drift*, and repeat. Alternatively, denoise the raw image before performing drift correction.
- **Shading remains inhomogeneous after correction.**
  **Possible reasons:** (1) The background image generated by Gaussian blurring is nonideal and still contains foreground structures. (2) The background image and target image do not share the same illumination pattern.
  **Solutions:** (1) Adjust the Gaussian blur kernel size and repeat until no obvious foreground features remain in the background image. (2) Reacquire the experimental image, if not possible, generate a background image as described above.

## Stage 2: Background removal

Before detailing background removal approaches in VHI, we present an overview of the spectral background composition for each modality to facilitate interpretation. As illustrated in **Fig. 4**, background sources and corresponding removal protocols are summarized for CARS, SRS, and MIP.

### 1. CARS:

**TIMING: 10 min**

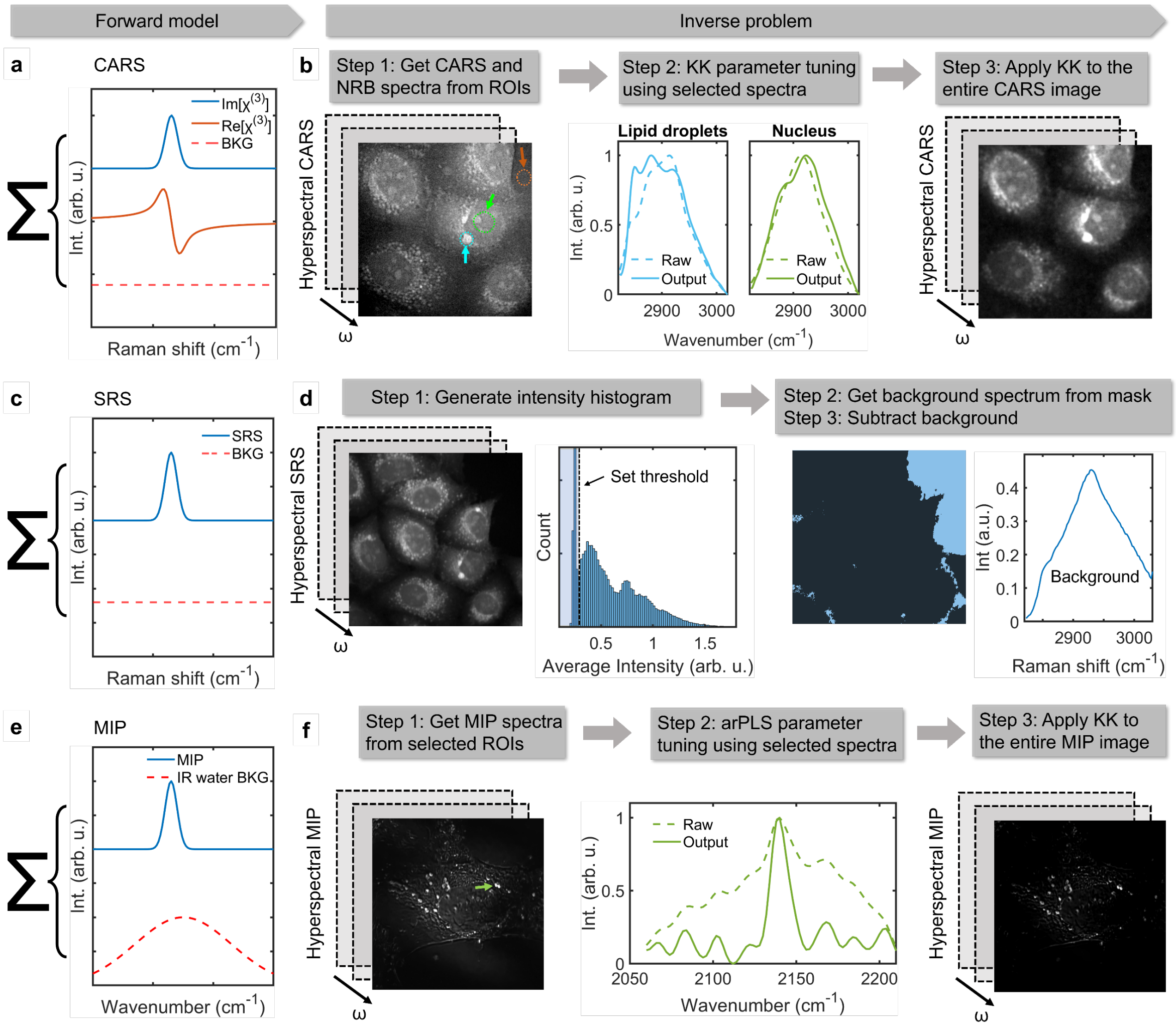

**Figure 4. Background removal for SRS, CARS, and MIP**. (a-b) Forward model of CARS spectroscopy and 3 steps for NRB removal via KK. (c-d) Forward model of SRS spectroscopy and 3 steps for linear background subtraction. (e-f) Forward model of MIP spectroscopy and 3 steps for inhomogeneous background removal via arPLS.

As shown in the signal composition of CARS (**Fig. 4a**), the measured spectrum is distorted by contributions from the real part of $\boldsymbol{\chi}^{(\mathbf{3})}$, corresponding to the NRB. This distortion is mathematically related to the imaginary part, which encodes the resonant vibrational response carrying chemical information. The relationship between the real and imaginary part is described by the Kramers–Kronig (KK) relationship. Here, we provide both MATLAB and Python scripts that apply the time-domain KK algorithm[16] to retrieve the CARS spectrum from the distorted measurement. Both implementations are adapted from the software package CRIkit[63]. For ease of parameter tuning and debugging, we adopt a two-step approach: first optimizing KK parameters using representative spectra, followed by application of the optimized algorithm to the full hyperspectral dataset.

1) **Get NRB and representative spectra for algorithm optimization.** Open Fiji / ImageJ and load the hyperspectral CARS image. Identify ROIs with characteristic features based on morphological and spectral information. Select an additional ROI in a background region to represent the NRB. For each selected ROI, click *Image* →

*Stacks → Plot Z-axis Profile* to extract the spectrum. Click *Data → Save Data* , specify the file name and end with .csv extension to ensure the spectral data is saved in CSV format. An example ROI selection is provided in **Fig. 4b**. Lipid and cell nucleus ROIs are selected based on the spatial and spectral signatures.

2) **Test KK algorithm with representative CARS spectra.** Open the MATLAB script `main_KK.m` or Python script `main_KK.py`. Execute the script section-by-section via the *Run Section* command.
   a) **Section 1: Load CARS and NRB spectra**. First, calibrate the spectral window with at least two peaks with documented wavenumber positions `(r1 r2)`. Identify the corresponding frames of the two peaks `(f1 f2)`, set the number of spectral frames in `Nz`. The spectral window values are stored as `Wn`. Then load the spectral profiles for NRB and CARS from the .csv files generated in the previous step and store them as `I_NRB` and `I_CARS`.
   b) **Section 2**: **Test phase retrieval on example spectra**. Run the KK algorithm `KKHilbert` using `I_NRB` and `I_CARS` as inputs. The reconstructed Raman-like spectrum is stored as `KK_ideal_imag`. Plot the input spectra and the KK output, evaluate the quality of phase retrieval by referencing the peaks to the spontaneous Raman spectroscopy database.
   c) **Section 3: Load hyperspectral CARS image**. Specify the filename and filetype, and load the raw hyperspectral CARS dataset into variable `y`.
   d) **Section 4: Apply KK to the hyperspectral CARS image**. Execute the section to perform KK in a pixel-by-pixel manner. The processed image is stored as `y_kk`.
   e) **Section 5: Output**. Save the processed image as a 2D montage TXT file.

### Troubleshooting

Common failure cases for CARS background removal are discussed below.

- **Retrieved Raman-like spectrum is distorted**.
  **Possible reason**: NRB spectrum is not representative or contains resonant features.
  **Solution**: Move the focus to the coverslip, obtain NRB that is free of sample signal and representative of the background across the field of view.
- **High noise or oscillatory artifacts in retrieved spectra**.
  **Possible reason:** Low signal-to-noise ratio (SNR) or noise amplification during KK transformation.
  **Solution:** Apply denoising prior to KK processing.
- **Pixel-wise KK results appear unstable or spatially inconsistent.**
  Possible reason**:** Variability in NRB across the field of view or insufficient SNR at the pixel level. For a diagnostic check, compare KK results from individual pixels versus ROI-averaged spectra.
  Solution**:** Use a spatially averaged NRB, apply smoothing or denoising, or perform KK on averaged spectra before pixel-wise application.

## 2. SRS:

**TIMING: 5 min**

As shown in **Fig. 4c**, the non-Raman pump-probe background in SRS, including cross-phase modulation, two-color two-photon absorption, transient absorption, and photothermal lensing, exhibits a broad spectral response and is approximately homogeneous across the field of view. This enables the use of a simple linear model to estimate and subtract the background from the raw hyperspectral image (**Fig. 4d**). Note that the background is saved instead of directly subtracted from the SRS image. Removal of the background is implemented in the final spectral unmixing stage.

Open the MATLAB script `main_SRS_LinSub.m` or Python script `main_SRS_LinSub.py`, execute the code using *Run Section*:

1) **Section 1: Load the hyperspectral SRS image**. Specify `filename`, `filetype`, the number of spectral frames (`Nz`), and load the image. The SRS image stack is stored as a 3D datacube, `y`.
2) **Section 2: Mask the background area and measure the background spectrum**. Project the 3D image along the spectral dimension by averaging to obtain `y_proj`. Plot the histogram of the projected image. The intensity histogram generally contains multiple Gaussian-distributed clusters, where background pixels form a cluster with the lowest mean intensity. Set the threshold value (`bkg_threshold`) to separate the foreground and background. The optimal threshold value should be set slightly above the high-intensity tail of the background Gaussian cluster (e.g., mean + 2–3 standard deviations). Apply the threshold to the projected image to verify that the background regions are correctly masked.
3) **Save background spectrum**. Take the average spectra from the masked background area and store it as `BG_spectrum`. Save the background as ‘SRS_BKG.csv’.

### Troubleshooting

Common failure cases for SRS background removal are discussed below.

- **Cannot get a threshold value to mask all the background regions**.
  **Possible reason**: The image contains shading error.
  **Solution**: Run shading correction in Stage 1 and repeat.
- **Background and foreground cannot be well separated.**
  **Possible reason**: (1) Low SNR or (2) the background pixel cluster contains too few pixels.
  **Solution**: (1) Run denoising in Stage 1. (2) Use an input image containing more background regions.

## 3. MIP:

**TIMING: 5 min**

Due to the broad absorption spectrum of water in the mid-infrared region, MIP spectra are often distorted by water background contributions. Fortunately, the water absorption profile is significantly broader than the characteristic vibrational peaks of most target molecules. By leveraging this distinction, the water background can be effectively removed using an asymmetric reweighted penalized least squares (arPLS) fitting approach. The method is adapted from the software package CRIkit[63].

1) **Get representative spectra for algorithm optimization.** Like CARS background removal, we first use single-pixel spectra to test and optimize the arPLS parameters. Open the hyperspectral MIP image in Fiji / ImageJ. Select ROIs enriched in IR signatures. Click *Data → Save Data* , specify the file name with .csv extension to save the data in CSV format.

- **CRITICAL** For the remaining steps, open the MATLAB script `MIP_arPLS_DECIPHER.m` or Python script `MIP_arPLS_DECIPHER.py`. Execute the script section-by-section via the *Run Section* command:

2) **Section 1: Load single-pixel spectra.** Specify the sample spectra filename in `Spec_filename`, load the MIP spectrum into variable `raw_spec`.
3) **Section 2: Fine-tune the parameters in arPLS.** Set values for `smoothness_param` and `min_diff`, and execute the function `arPLS_baseline_v0` using the input spectrum and the set parameters. Begin with the default values for the two parameters. `smoothness_param` controls the background curve smoothness; higher values produce a smoother baseline, whereas lower values allow more local variation. `min_diff` defines the convergence threshold and can typically be kept at the default value of 1e-1. Iteratively adjust `smoothness_param` (and, if necessary, `min_diff`) until an optimal background correction is achieved, as indicated by a smooth baseline without distortion of the underlying spectral peaks.
4) **Section 3: Load hyperspectral MIP image.** Specify the filename and filetype, and load the raw hyperspectral image into variable `y`.
5) **Section 4: Apply arPLS algorithm to the entire hyperspectral MIP image.** Execute the section to perform arPLS in a pixel-by-pixel manner. The processed image is stored as `y_arpls`.
6) **Section 5: Output**. Save the processed image as a 2D montage TXT file.

### Troubleshooting

Common failure cases for MIP background removal by arPLS are discussed below.

- **Baseline is over-smoothed and distorts spectral peaks.**
  **Possible reason**: `smoothness_param` is set too high, forcing an overly smooth background.
  **Solution**: Decrease `smoothness_param` and repeat the fitting. Ensure that the baseline follows the broad background without affecting narrow spectral features.
- **Residual background remains after correction.**
  **Possible reason**: `smoothness_param` is too low, allowing the baseline to follow noise or local fluctuations.
  **Solution**: Increase `smoothness_param` to better capture the broad background component.
- **Baseline fitting shows oscillations or follows noise fluctuations.**
  **Possible reason**: Noise level is high or parameter settings allow overfitting.
  **Solution**: To confirm, examine the baseline curve for rapid fluctuations correlated with noise. Increase `smoothness_param` or apply denoising (e.g., BM4D or SPEND) prior to arPLS.

## Stage 3: Spectral signature identification

DECIPHER includes four complementary methods to identify basis spectra for spectral unmixing, as shown in **Fig. 5**. Rationales for choosing different methods and detailed operating procedures are provided for each approach.

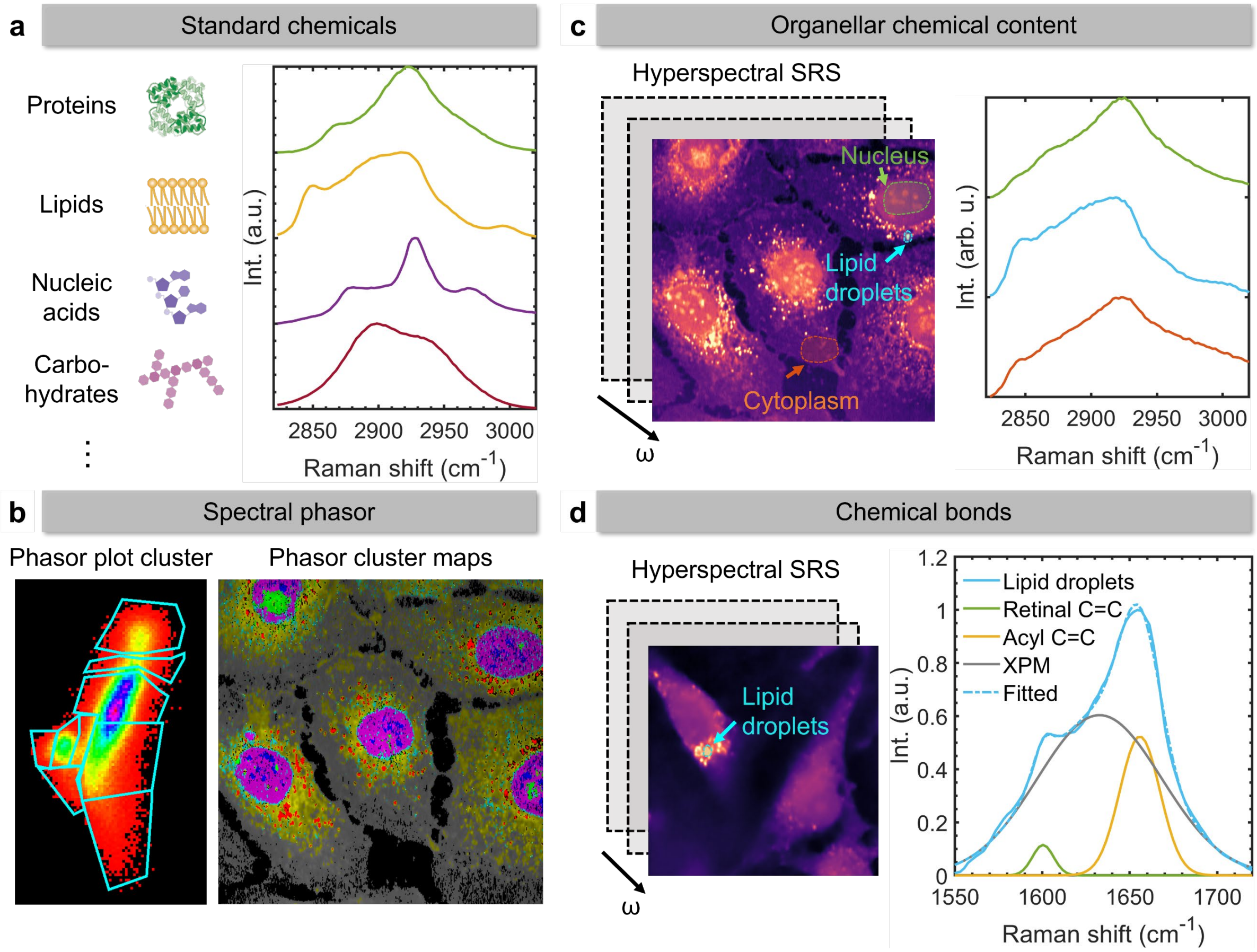

**Figure 5. Spectral signature identification methods**. (a) Supervised by the prior knowledge of the chemical composition of the system, reference spectra are measured from external standard chemicals. (b) Unsupervised spectral profile generation via spectral phasor dimension reduction and manual clustering. (c) Based on the morphology of organelles in the hyperspectral image, extract organellar chemical contents from regions of interest. (d) Based on the knowledge of the chemical bonds, decompose the organellar spectra into peaks of different bonds.

## 1. Standard chemicals

The most straightforward method to obtain the basis spectra for unmixing is to measure pure chemical standards when prior knowledge of the chemical composition is available or can be reasonably inferred (**Fig. 5a**). Such knowledge can be obtained from other sources such as mass spectrometry or from literature. This approach is suited for systems with known composition, where the objective is to characterize the spatial distribution and temporal dynamics of specific species in relation to biomedical questions or applications. The procedure for obtaining the basis spectra from standard samples is as follows:

1) **Prepare standard samples. TIMING < 20 min.** Obtain pure chemical standards from commercial vendors or isolate target molecules from biological samples (e.g., cells or tissues) using appropriate purification methods. To minimize spectral variability between solid and liquid states, prepare the standards in solution or as nanoemulsions when the compounds are initially in solid form.
2) **Measure spectra from standard samples. TIMING < 5 min.** Acquire the spectral profiles of the standard samples using the same imaging system and acquisition settings as those used for the target samples.

3) **Save the spectra. TIMING ~1 min.** For each standard chemical, open the hyperspectral image of the standard sample in Fiji / ImageJ. Select sample area and plot the spectrum using *Image→ Stacks→Plot Z-axis Profile*. Click *Data → Save Data* and specify a name with the .csv extension to save the spectrum in CSV format.

### Troubleshooting

Common issues encountered during acquisition of standard reference spectra and recommended corrective actions are summarized below.

- **Measured spectra differ between sessions or are inconsistent with expected reference spectra.**
  **Possible reason**: Variations in experimental conditions (e.g., laser power, spectral window, detector settings) or sample preparation.
  **Solution**: Acquire standard and target spectra within the same experimental session using identical instrument settings. Recalibrate the spectral axis if necessary.
- **Spectra contain unexpected background signals or baseline offsets.**
  **Possible reason**: Contamination from solvent, substrate, or surrounding media.
  **Solution**: Subtract background spectra, minimize contamination during sample preparation, and ensure clean substrates.
- **Extracted spectra vary across different ROIs of the same sample**.
  **Possible reason**: Spatial inhomogeneity or inclusion of mixed phases.
  **Solution**: Select spatially uniform regions and average spectra from multiple ROIs to obtain representative reference spectra.

## 2. Spectral phasor

Spectral phasor is a dimensionality reduction approach which projects high-dimensional spectral data into a two-dimensional representation by taking the first harmonic of the Fourier transformation. Signatures of a spectral peak in the original space, including peak width and peak position, are preserved in the phasor plot and encoded as angular and radial coordinates, respectively. Spectra with similar characteristics form clusters in the phasor space, which can be grouped and mapped back to the spectral domain. With manual clustering and inspection of the spatial distribution of the clustered data points in the hyperspectral image, users can derive spectral references in an unsupervised manner.

- **CRITICAL** Spectral phasor analysis is implemented as a plug-in in ImageJ. The plug-in can be downloaded from the GitHub repository of DECIPHER. Install the plug-in before proceeding with the following steps.

1) **Generate phasor plot. TIMING ~5 min.** Open ImageJ and load the hyperspectral dataset as an image stack. Navigate to *Plugins → Spectral+phasor* and click *Spectral Phasor*. In the dialog window, set the *Threshold* parameter (default: 50) to exclude background pixels, then click *OK*. It is recommended to initially set the value to 0 and increase it if background data points interfere with clustering of the target species.
2) **Cluster phasor data points. TIMING ~15 min.** Open the ROI Manager by selecting *Analyze → Tools → ROI Manager*. Using the *Polygon selection* tool, manually outline clusters of data points in the phasor plot. Then select *Plugins → Spectral+Phasor → Phasor to Image* to map the selected data points back to the spatial domain. The corresponding spatial distribution will be displayed as a new 2D image. If the resulting map corresponds to identifiable structures (e.g., specific organelles), add the selected region to the ROI Manager. Repeat the clustering process for additional regions in the phasor plot until the majority of data points are appropriately assigned. An example of clustering and the corresponding mapped images is shown in **Fig. 5b**.

3) **Save the segmented spectra. TIMING ~ 1 min.** For each clustered ROI, use the segmentation mask in the previous step to obtain an average spectrum. Export the spectrum as a CSV file using the same procedure described above.

## Troubleshooting

Common issues encountered during spectral phasor analysis and recommended corrective actions are summarized below.

- **Could not open the spectral phasor plug-in**.
  **Possible reason**: Software compatibility issue.
  **Solution**: Certain Fiji distributions may exhibit compatibility or stability issues with this plug-in; if encountered, we recommend using a standard ImageJ installation.
- **Phasor plot shows no clear clustering of data points**.
  **Possible reason**: Low SNR or low datapoint density.
  **Solution**: Inspect raw spectra and spatial images for noise levels. Run denoising if the SNR is too low. If the datapoint density is too low, concatenate multiple images to increase the datapoint density in the phasor plot.
- **Background data points dominate the phasor plot and obscure clusters.**
  **Possible reason:** Threshold parameter is set too low, allowing background pixels to be included.
  **Solution**: Increase the *Threshold* value to exclude background pixels while ensuring that relevant signal pixels are retained.
- **Clusters are poorly separated or overlap significantly regardless of SNR**.
  **Possible reason**: Spectral signatures are highly similar or insufficiently resolved.
  **Solution**: Increase spectral resolution, if possible, to improve separability. Alternatively, restrict the analysis to specific regions by masking areas corresponding to individual types of organelles and generating phasor subplots. Use these subplots to identify organelle-specific clusters, then transfer and refine these cluster selections in the full phasor plot.

## 3. Organelle-specific grouping

An alternative approach for obtaining basis spectra is to leverage organelle-specific spatial features, such as morphology and size, to define regions of interest (ROIs) in the hyperspectral image and extract the corresponding spectra. Spatial information may be derived from prior knowledge of organelle morphology or from complementary imaging modalities (e.g., fluorescence labeling) [57]. A representative example is shown in **Fig. 5c**. The procedure is outlined below:

1) **Load hyperspectral image**. **TIMING ~2 min.** Open the target hyperspectral dataset in Fiji / ImageJ. Generate a 2D projection using *Image → Stacks → Z Project* with the *Average Intensity* option.

**2)** **Select ROIs with target organelles**. **TIMING ~5 min.** Using the *Polygon selection* tool, manually outline regions corresponding to different organelles in the 2D projection. Add each ROI to the *ROI Manager*.

**3)** **Generate organelle-specific spectra**. **TIMING ~2 min.** Apply the ROIs to the hyperspectral stack and extract spectra using *Image → Stacks → Plot Z-axis Profile* to obtain the corresponding spectral profiles.

4) **Save the segmented spectra. TIMING ~1 min.** For each ROI, use the spatial mask defined in the previous step to compute the average spectrum. Export and save the spectra following the procedure described above.

5) **Repeat for additional organelles.** Repeat steps 2-4 for all organelles of interest to obtain a set of representative basis spectra**.**

### Troubleshooting

Common issues encountered during organelle-guided spectral grouping and recommended corrective actions are summarized below.

- **Extracted spectra are inconsistent across ROIs of the same organelle**.
  **Possible reason**: ROI selection includes heterogeneous regions or mixed structures.
  **Solution**: To confirm, compare spectra from multiple ROIs assigned to the same organelle; assess variability in peak positions and intensities. Refine ROI selection to include only spatially homogeneous regions. Use smaller or more carefully defined ROIs and average spectra from multiple regions to improve robustness.
- **Extracted spectra contain background contamination**.
  **Possible reason**: ROIs include surrounding background or neighboring structures, or the input image contains strong background.
  **Solution**: Tighten ROI boundaries and exclude background. Run background subtraction described in the previous stage.
- **Different organelles yield similar or overlapping spectra.**
  **Possible reason:** Limited spectral contrast or strong biochemical similarity between components.
  **Solution**: Increase spectral resolution if possible, combine this method with spectral phasor analysis for improved separation, or incorporate additional prior information (e.g., fluorescence labeling).
- **Spectra are noisy or unstable**.
  **Possible reason**: Low signal-to-noise ratio (SNR) or insufficient averaging.
  **Solution**: Apply denoising prior to spectral extraction or increase ROI size (while maintaining homogeneity) to improve averaging.

## 4. Chemical bonds

Organellar spectral profiles can be further decomposed into contributions from specific chemical bonds to provide more detailed biochemical information. This approach is most effective when the spectral window is relatively sparse and peak assignments are well established. A representative example is shown in **Fig. 5d**. The procedure is outlined below:

1) **Obtain raw spectra**. **TIMING ~10 min.** Acquire spectra from target ROIs following the procedure described in the previous reference selection method.
2) **Fit peaks to the raw spectra. TIMING ~ 5 min.** Open the MATLAB script `Main_Gaussian_Peak_Fitting.m` or Python script `Main_Gaussian_Peak_Fitting.py`. An example of 3-component fitting (as shown in **Fig. 5d**) is provided in the script. Modify the script as needed for the target dataset. Execute the workflow section-by-section:
   a) **Section 1: Load data.** Load the 1D spectral data generated in the previous step.
   b) **Section 2: Define peak model and parameter ranges**. Define the model as a linear combination of Gaussian peaks. Specify the number of peaks and provide initial estimates for peak amplitude, position, and width in `startVals`. To improve stability, set upper and lower bounds for each parameter in `opts.Lower` and `opts.Upper`, respectively.
   c) **Section 3: Fit the raw spectrum with the proposed peaks configuration**. Run the fitting routine to estimate the Gaussian components and obtain optimized parameters.
   d) **Section 4: Evaluate the results**. Assess fit quality by comparing the reconstructed spectrum (sum of fitted peaks) with the original spectrum. If satisfactory, proceed to export results.
   e) **Section 5**: **Save single-peak signatures.** Save each fitted peak as a separate CSV tabular data file for downstream analysis.

## Troubleshooting

Common issues encountered during Gaussian peak fitting and recommended corrective actions are summarized below.

- **Poor fit quality (large residuals or mismatch with experimental spectrum)**.
  **Possible reason**: Incorrect number of peaks or inappropriate initial parameter estimates.
  **Solution**: Compare the reconstructed spectrum with the raw spectrum and inspect residuals for systematic patterns. Adjust the number of peaks based on known spectral features, refine initial estimates for peak position and width, and ensure that parameter bounds are physically reasonable.
- **Overfitting (excessive number of peaks or unrealistic peak shapes).**
  **Possible reason**: Too many peaks included in the model or overly flexible parameter bounds.
  **Solution**: Check whether fitted peaks correspond to known spectral features and whether residuals are randomly distributed. Reduce the number of peaks and constrain parameter ranges based on prior knowledge of peak assignments.
- **Fit fails to converge or produces unstable results.**
  **Possible reason:** Ill-conditioned fitting problem or inappropriate parameter bounds.
  **Solution**: Monitor convergence behavior and inspect whether parameters hit boundary limits. Tighten parameter bounds, normalize the input spectrum, or reduce the number of peaks.

# Stage 4: Spectral unmixing

Spectral unmixing is the final stage used to generate quantitative concentration maps of target molecules based on the spectra obtained in Stage 3. DECIPHER provides two approaches—pixel-wise LASSO and augmented MCR-LASSO—depending on whether the input spectral references are fixed or require refinement.

When the spectral references are accurate and do not require modification, pixel-wise LASSO can be used to directly estimate concentration maps. In cases where the initial spectral references do not yield satisfactory fitting results, augmented MCR-LASSO can be applied to iteratively update both the basis spectra and the corresponding concentration maps, thereby improving model accuracy.

- **CRITICAL** When performing spectral unmixing on a batch of hyperspectral datasets, both the basis spectra and the sparsity parameter must be kept consistent to ensure that the resulting concentration maps are quantitatively comparable across scans. For augmented MCR-LASSO, the basis spectra are iteratively updated during unmixing; therefore, all datasets intended for quantitative comparison should be processed jointly

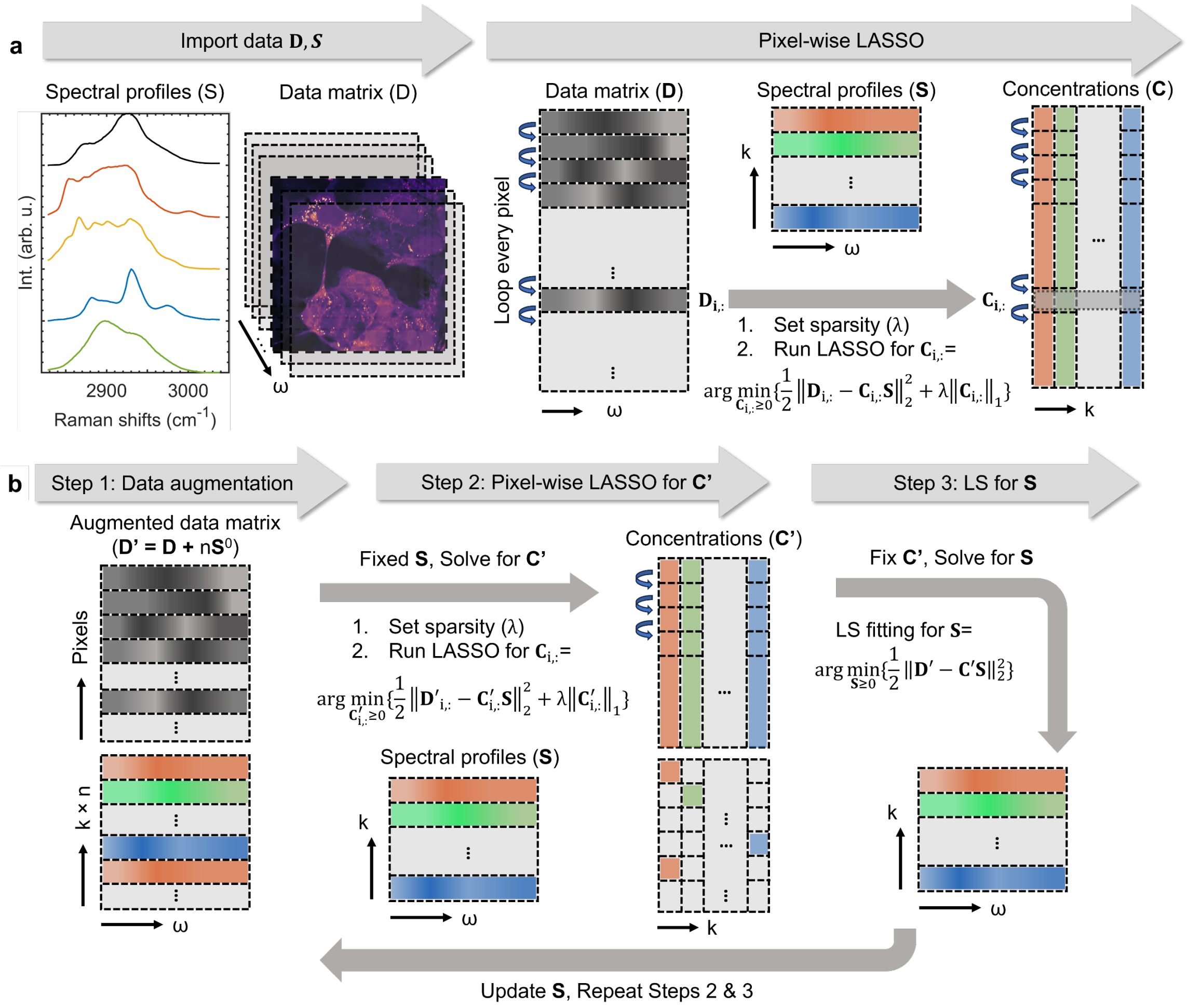

**Figure 6. Illustration of spectral unmixing methods**. (a) Pixel-wise LASSO. (b) Augmented MCR-LASSO.

as a single batch to ensure that the estimated endmember spectra remain consistent across scans.

- **CRITICAL**. It is recommended to first apply pixel-wise LASSO for spectral unmixing due to its lower computational cost and simpler implementation. Augmented MCR-LASSO should be used only when the initial spectral references yield unsatisfactory fitting results or when the resulting concentration maps are not physically interpretable.

## 1. Pixel-wise LASSO

A graphical overview of the steps for pixel-wise LASSO workflow is included in **Fig. 6a**. The algorithm is implemented in both MATLAB and Python. Detailed procedures are described below:

Open the MATLAB script `main_LASSO.m` or the Python script `main_LASSO.py`. Execute the workflow section-by-section as described in previous stages.

1) **Section 1: Load basis spectra for spectral unmixing**. **TIMING ~ 2 min.** Using standard samples, calibrate the spectral window with two documented peaks at wavenumbers `r1` and `r2`. Identify the corresponding spectral frames as `f1` and `f2`, and set the total number of spectral frames as `Nz`. Next, specify the data directory in `datadir`, place the CSV files containing the basis spectra in this directory, and define their names in the `components` variable. Run this section to store the calibrated spectral axis in `Wn` and the basis spectra for unmixing in `ref`.
2) **Section 2: Load hyperspectral image**. **TIMING ~ 1 min.** Place the hyperspectral image, either as a 2D TXT montage or 3D TIFF image stack, in the data directory saved in `datadir`. Specify `filename` and `filetype`, then run the section to load the hyperspectral image as a 3D data matrix, `y`.
3) **Section 3**: **Background removal (Optional)**. **TIMING ~ 1 min.** Save the background profile in the same data folder `datadir`. Specify the background filename in `bgfilename`. Run the section to obtain the background-subtracted hyperspectral image in `y_sub`. Use `y_sub` as the input for subsequent spectral unmixing if this section is executed, otherwise, use `y`.
4) **Section 4: Run pixel-wise LASSO and plot results**. **TIMING ~ 5 min.** Set the sparsity values in variable `l`. Set variables `a` and `iter` to control the convergence behavior. Run this section to obtain the concentration maps, `C`, and reconstructed hyperspectral image, `y_recon`. The concentration maps for all components are plotted for visual inspection. Residual traces are output during the optimization to monitor convergence of the non-negative LASSO algorithm. Possible warning signs are shown in **Supplemental Table 3**.
5) **Section 5: Analyze the results using residual maps and outputs**. **TIMING ~ 5 min.** Specify the input values for the function *interactive_residual_viewer* and run this section to generate an interactive residual map for further evaluation of the unmixing results. Select individual pixels or draw ROIs to display the raw spectrum, reconstructed spectrum, and residual spectrum. Examine these outputs to assess unmixing performance and identify potential fitting errors. **Supplemental Fig. 4** is included to highlight the operations of interactive residual viewer.

6) **Section 6: Save the results**. **TIMING ~ 1 min.** When the output is satisfactory, set the output file path in `opt_filepath` and save the concentration maps in TXT image format.

## Troubleshooting

During ADMM-based non-negative LASSO unmixing, monitor both optimization convergence and spectral fitting quality at each iteration. The implementation reports normalized changes in the concentration variable, the non-negative auxiliary variable, and the ADMM dual variable, together with the spectral reconstruction residual, `residualFit`. The first three residuals evaluate whether the ADMM solver is converging, stagnating, or oscillating, whereas `residualFit` evaluates how well the unmixed concentration maps and basis spectra reconstruct the measured hyperspectral data. Decreasing and plateauing ADMM residuals indicate stabilization of the optimization, while a low and stable `residualFit` indicates adequate spectral reconstruction. Users should inspect these residual traces before interpreting the final concentration maps, because numerical convergence does not necessarily guarantee good spectral fitting if important spectral components are missing or if residual background remains.

Common issues for pixel-wise LASSO unmixing and recommended corrective actions are summarized below.

- **Strong crosstalk between concentration maps**.
  **Possible reason**: Sparsity parameter is too low or the basis spectra are highly overlapping.
  **Solution**: Increase the sparsity parameter for the channels with strong crosstalk and repeat Sections 4-5 to check whether crosstalk is reduced while the fitting errors remain minimal. If the issue persists, adjust the basis spectra in Stage 3 and repeat.
- **Concentration maps are overly sparse or missing expected structures.**
  **Possible reason**: Sparsity parameter is too high.
  **Solution**: Check whether known spatial features disappear and whether residual error increases in expected signal regions. If so, decrease the sparsity parameter and rerun Sections 4-5.
- **High residual error remains after unmixing.**
  **Possible reason**: Missing or inaccurate basis spectra.
  **Solution**: Use residual maps to identify spatially localized fitting errors and compare raw, reconstructed, and residual spectra. Update or add basis spectra, improve background subtraction, or consider augmented MCR-LASSO.
- **Residual spectra show systematic peaks.**
  **Possible reason**: The input basis spectra library is incomplete.
  **Solution**: Examine whether residual peaks correspond to known Raman bands or expected analytes. Add the missing basis spectrum if available, or perform spectral phasor/ROI-based spectral identification to derive additional references.
- **Concentration maps are noisy or spatially fragmented.**
  **Possible reason**: Input hyperspectral image has low SNR or denoising was insufficient.

**Solution**: Compare raw image quality and residual map structure. Apply or improve denoising before unmixing, such as BM4D or SPEND, and rerun LASSO.

- **Results are inconsistent across batch datasets.**
  **Possible reason**: Basis spectra, spectral calibration, or sparsity parameters differ across scans.
  **Solution**: Use the provided batch processing script to ensure all input parameters are consistent.

## 2. Augmented MCR-LASSO

A graphical overview of the augmented MCR-LASSO workflow is shown in **Fig. 6b**. The algorithm extends standard pixel-wise LASSO to address cases where the input basis spectra are inaccurate and lead to large fitting residuals. Detailed description and implementation of the algorithm are provided in Supplemental Note 2. The algorithm is implemented in both MATLAB and Python, and detailed procedures are described below:

Open the MATLAB script `main_Augmented_MCR_LASSO.m` or the Python script `main_Augmented_MCR_LASSO.py`. Execute the workflow section-by-section as described in previous stages.

1) **Sections 1-3**. **Loading basis spectra, loading the hyperspectral dataset, and performing background removal**. **TIMING ~ 5 min.** The procedures in Sections 1-3 are identical to those for pixel-wise LASSO. Refer to the previous descriptions for details.
2) **Section 4: Set sparsity level, augmentation level, and execute augmented MCR-LASSO**. **TIMING ~ 10 min.** Set the sparsity values in variable `l`. Define variables `a` and `iter` to control the convergence behavior. Specify the level of data augmentation in `augnum`, which determines the number of replicated input basis spectra used to stabilize updates. Run this section to obtain the concentration maps, `C`, and the updated basis spectra, `ref_new`. The concentration maps and updated basis spectra are plotted for analysis.
3) **Section 5: Analyze the results using residual maps and outputs**. **TIMING ~ 5 min.** Same as the procedures for Section 5 in pixel-wise LASSO, further evaluate the unmixing results using the interactive residual viewer, the updated basis spectra, and the output concentration maps. Verify that the updated spectra and concentration maps are both physically interpretable, and that residual maps do not contain systematic features.
4) **Section 6: Save the results**. **TIMING ~ 1 min.** When the results are satisfactory, set the output file path in `opt_filepath` and save the concentration maps in TXT image format.

- **CRITICAL** Because augmented MCR-LASSO changes the basis spectra, it is necessary to ensure the updated basis spectra are consistent if multiple images are being analyzed for quantitative comparison of the concentration profiles. Under such circumstances, we recommend either concatenating all the images for joint processing, or use pixel-wise LASSO when the basis spectra update is satisfactory.

### Troubleshooting

In MCR-LASSO, users should monitor both convergence residuals and reconstruction residuals. A decrease in `residualC` indicates stabilization of concentration maps, whereas an increase or oscillation in `residualS` indicates instability or drift of the recovered spectral profiles. If `residualS` increases while the reconstruction residual `residualFit` remains unchanged or worsens, additional ALS iterations are unlikely to improve the model and may instead distort the recovered spectra. In such cases, users should stop at the iteration before spectral drift, increase the spectral augmentation strength, improve initialization, adjust the sparsity parameter, or remove/merge highly correlated basis spectra.

Other common issues and recommended corrective actions are summarized below. Also refer to the troubleshooting guide for standard pixel-wise LASSO.

- **Updated basis spectra are not physically interpretable (e.g., distorted peak shapes or shifted peaks)**.
  **Possible reason**: Insufficient augmentation on the input basis spectra, inaccurate library of the input spectra, or low image SNR.
  **Solution**: Increase the augmentation level, improve the initial basis spectra, or denoise the input image and reference.
- **Basis spectra update is negligible and high residual error persists.**
  **Possible reason:** Too much augmentation on the input basis spectra, inaccurate library of the input spectra, or low image SNR.
  **Solution:** Decrease the augmentation level, improve the initial basis spectra, or denoise the input image and reference.
- **Concentration maps are overly sparse or contain non-physical spatial patterns**.
  **Possible reason**: Sparsity levels are inadequate. Fine-tune the values following similar procedures discussed in the troubleshooting for pixel-wise LASSO.

Finally, we provide scenarios where the methods should be abandoned. LASSO- and MCR-LASSO-based unmixing assume that the measured hyperspectral data can be approximated as a linear combination of a limited number of chemically meaningful basis spectra, with residual variations primarily arising from noise or correctable background. Users should reconsider or abandon these approaches when this assumption is not satisfied. Warning signs include persistently high reconstruction residuals after parameter optimization, spatially structured residual maps, recovered concentration maps that lack physical or biological interpretability, strong spectral drift in MCR-LASSO, or inconsistent components across repeated runs or different initializations. These behaviors may indicate missing chemical components, inappropriate basis spectra, severe spectral collinearity, low SNR, uncorrected background, sample motion, detector saturation, photodamage, or nonlinear spectral distortions. In such cases, further tuning of sparsity or augmentation parameters is unlikely to produce reliable quantitative maps. Users should instead improve data quality or preprocessing, acquire additional reference spectra, revise the component model, or use alternative analyses such as spectral phasor analysis, ROI-based spectral comparison, dimensionality reduction, or targeted peak-ratio measurements.

# Anticipated Results

The example image sets demonstrated throughout this protocol are available in the Figshare repository (https://doi.org/10.6084/m9.figshare.31014862). These datasets include representative hyperspectral images of various biological and material samples acquired from vibrational imaging modalities such as SRS, CARS, and MIP. The datasets vary in SNR, SBR, spectral window, availability of basis spectra, and objective of analysis. Collectively, they are designed to demonstrate the applicability of all methods across the four stages of the DECIPHER pipeline, with each processing module illustrated in at least one dataset-specific workflow.

## Dataset 1: CH SRS for high-content metabolic imaging of cells

The first example dataset demonstrates hyperspectral SRS imaging in the CH region for high-content chemical mapping of major metabolic species in cells. Understanding the metabolic microenvironment and its reprogramming in cells is critical in cancer biology, yet imaging tools with sufficient resolution and specificity remain limited. Here, we combine spectral focusing-based hyperspectral SRS in the CH region and DECIPHER to deliver high-content metabolic maps.

Hyperspectral SRS data were acquired using a home-built SRS system based on a dual-output femtosecond laser (Insight DeepSee+, Spectra Physics) operating at 80 MHz. The synchronized pump beam had a tuning range of 680 nm to 1300 nm, and the Stokes was fixed at 1040 nm. High-dispersion glass rods were used to chirp the femtosecond beam to ~ 2 picoseconds. For this dataset, imaging was performed with the pump at 800 nm to capture CH peaks of major metabolites in the 2830-3030 $cm^{-1}$ window. U87 ovarian cancer cells were used as the model system. Standard chemicals were measured under identical conditions to provide basis spectra for target metabolites. These include glycerol trioleate (TAG) for lipids, bovine serum albumin (BSA) for protein, glucose (GLU) for carbohydrate, cholesterol (CHL) for cholesterol, and purified deoxyribonucleic acid (DNA) for nucleic acids. Details of sample preparation and imaging conditions can be found in the Supplemental Information.

The data processing workflow is summarized below, with key outputs shown in **Fig. 7**. The raw hyperspectral image file (`U87_CH_SRS_raw.txt`) is provided as a 2D TXT image montage. In Stage 1, Fast4DReg and BM4D were used to correct motion artifacts and improve SNR. The hyperspectral dataset was first loaded into Fiji to perform drift correction using Fast4DReg, with the parameters indicated in **Supplemental Fig. 1**. The noise level (0.05) was estimated by measuring the intensity standard deviation at background area. The corrected image was saved as `U87_CH_SRS_raw_drift_crtd.txt` (**Fig. 7a**). The noise level and the raw image were incorporated for BM4D denoising in Python or MATLAB, to output the denoised 2D TXT image `U87_CH_SRS_raw_drift_crtd_denoised.txt`. Comparison between the raw and the denoising output is shown in **Fig. 7b**. In Stage 2, the script `main_SRS_LinSub.m` or `main_SRS_LinSub.py` was executed to generate the background profile `SRS_BKG.csv`. In Stage 3, obtain the basis spectra from the standard chemicals. Open the raw TXT images of standard chemicals in Fiji/ImageJ to plot and save the spectra in CSV files, including `BSA.csv, TAG.csv, CHL.csv, DNA.csv, GLU.csv`. In Stage 4, open the MATLAB script

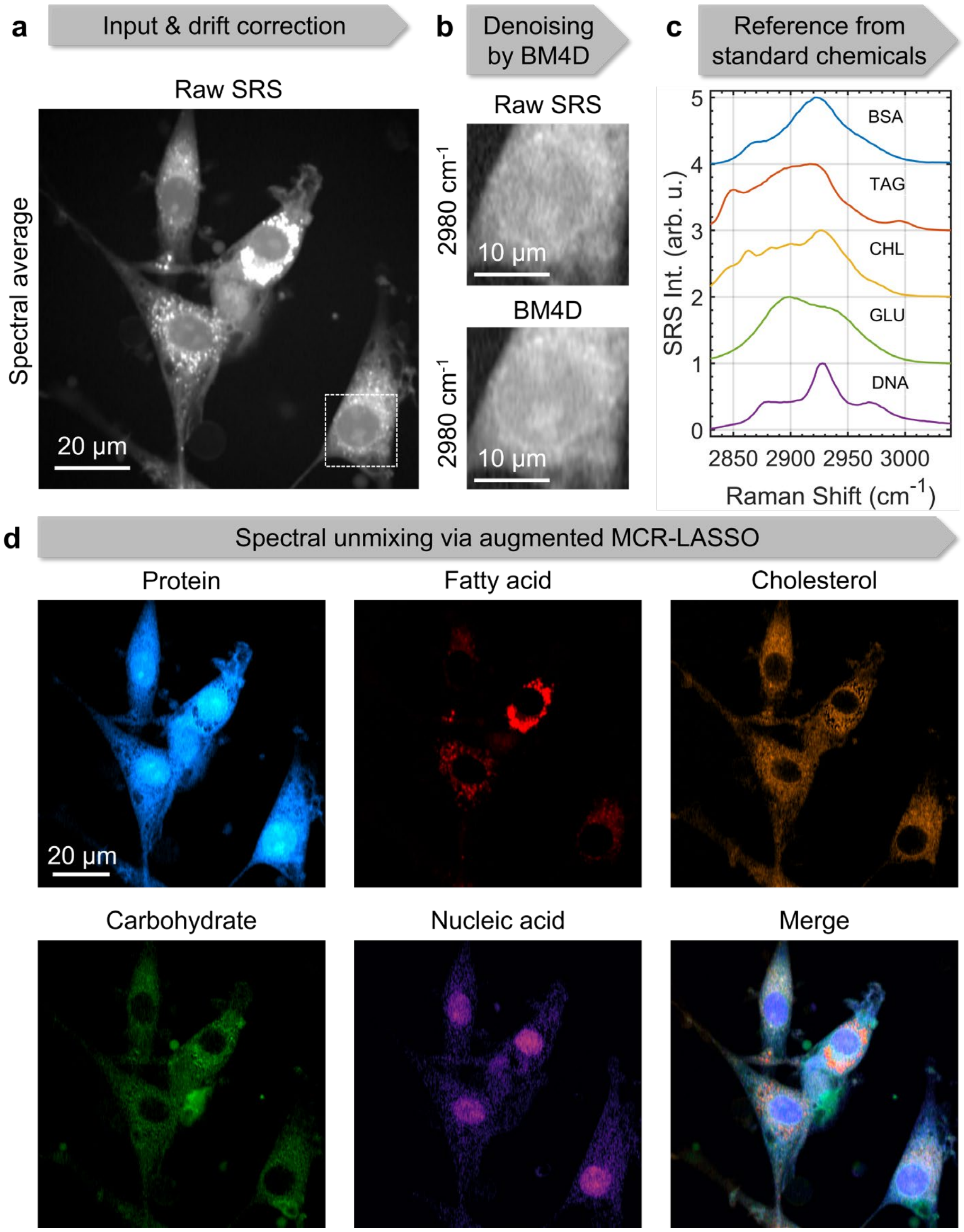

**Figure 7. Example DECIPHER processing workflow for CH hsSRS imaging of U87 cells**. (a) Raw hyperspectral SRS with drift correction. Spectral average of all the frames is shown. (b) Zoom-in view of the highlighted area in (a), including the raw SRS image and the BM4D denoising output. (c) Input spectral references using standard chemicals. BSA, bovine serum albumin; TAG, glycerol trioleate; CHL, cholesterol; GLU, glucose; DNA, Deoxyribonucleic acid. (d) 5-channel spectral unmixing with augmented MCR-LASSO.

`main_Augmented_MCR_LASSO.m` or the Python script `main_Augmented_MCR_LASSO.py` to unmix the hyperspectral image via augmented MCR-LASSO and analyze the residual. In Section 4 of the script, parameters for unmixing are `l = 1e-2`, `augnum = 1*Nx*Ny, iter = 10`. The resulting unmixing maps (saved as TXT images in a user-specified output folder) of 5 species and the composite image are shown in **Fig. 7d**. Contrast and brightness adjustments were 0-2 for the first three channels and 0-0.8 for the last two channels. The total execution time for this demonstration was approximately 25 minutes from import to export on a Windows desktop with the specifications discussed in the **Materials** section.

# Dataset 2: CH CARS for organellar chemical content mapping in cells

Dataset 2 demonstrates the performance of DECIPHER in CARS imaging without prior knowledge of the sample’s chemical composition. Ovarian cancer cells (OVCAR5) were imaged by hyperspectral CARS microscopy in the CH region, with the goal to map protein and lipid distributions. The images were captured by the same lab-built setup for SRS imaging in Dataset 1, with some minor differences in optical signal modulation and detection. Details of the CARS setup can be found in the Supplementary Information.

All stages in the DECIPHER pipeline were applied to enhance the SNR of the raw CARS image, remove the NRB via KK, extract basis spectra from organelles, and decompose the data into the concentration maps of protein and lipids via augmented MCR-LASSO. Key processing results for this dataset are shown in **Fig. 8**. As shown in **Fig. 8a-b**, in Stage 1, the raw hyperspectral CARS image was denoised by SPEND. A total of 6 CARS images of different FOVs were used for training, each augmented 4 times via rotation and flipping. A 4-layer U-Net was trained for denoising, with an initial learning rate of 0.0004. In Stage 2, the KK phase retrieval algorithm was applied to remove the NRB (**Fig. 8c**). In

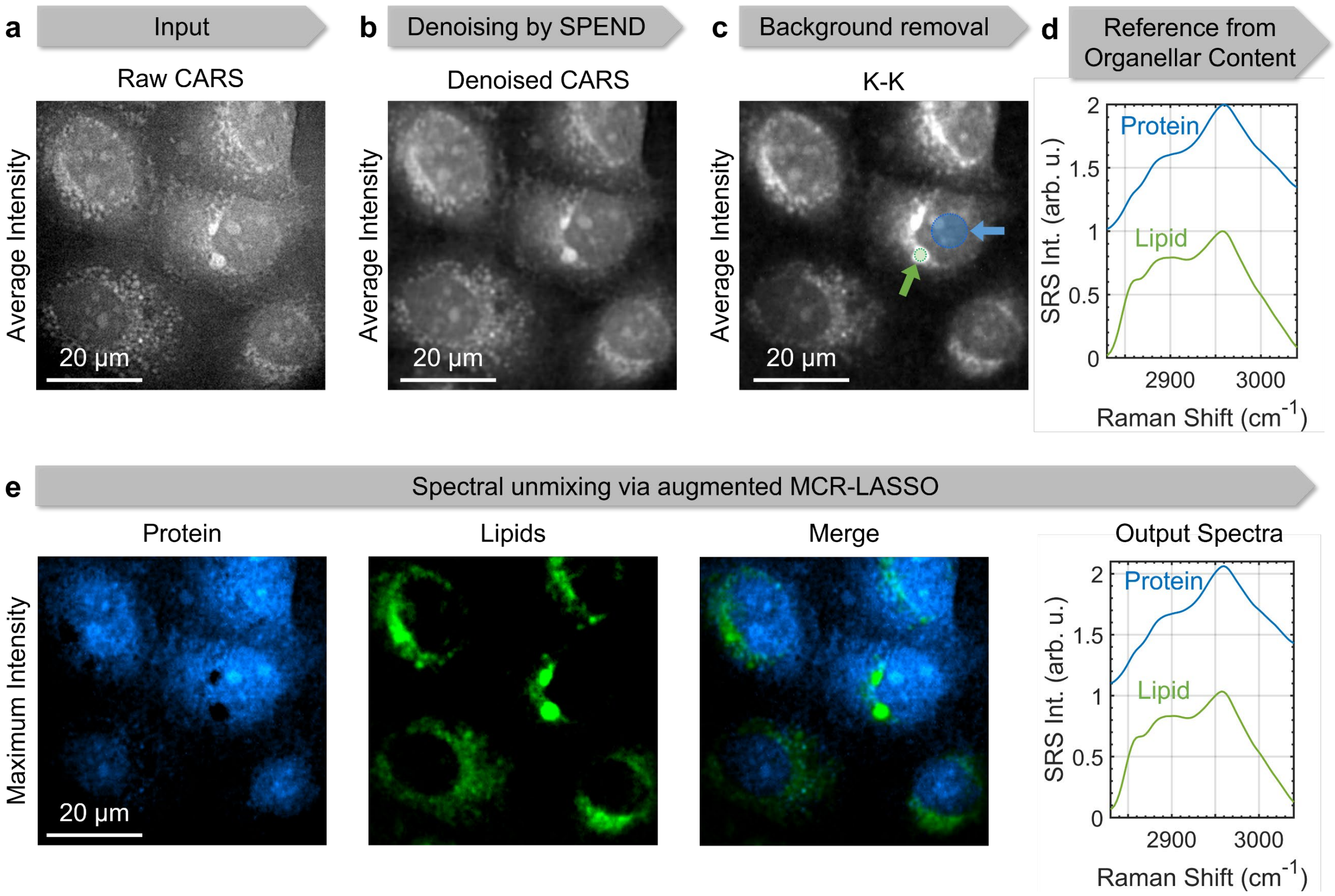

**Figure 8. Example DECIPHER processing workflow for CH CARS imaging of OVCAR5 cells**. (a) Raw hyperspectral CARS and (b) after SPEND denoising. (c) CARS after NRB removal by the KK algorithm. (d) Spectral profiles of protein and lipids derived from selected organelle areas in (c). (e) Spectral unmixing outputs of augmented MCR-LASSO, including the concentration maps and updated spectral profiles of protein and lipid.

Stage 3, representative spectra of protein and lipid species were extracted from the cell nucleus and lipid droplets ROIs (**Fig. 8c-d**). In Stage 4, the extracted spectra and the hyperspectral CARS image after Stage 2 were used as inputs to execute the augmented

MCR-LASSO algorithm in MATLAB or Python. In Section 4 of the script, parameters for unmixing are `l = 1e-2`, `augnum = 1*Nx*Ny, iter = 10`. Results of the output concentration maps (saved as TXT image files in a user-specified folder) are shown in **Fig. 8e**. The total runtime for this workflow was 60 min using the Linux Desktop with specifications described in the **Materials** section, the major computing bottleneck is network training for SPEND.

## Dataset 3: MIP imaging of drug treatment on human skin

Dataset 3 is used to demonstrate the application of DECIPHER in MIP microscopy of skin tissue to study the treatment of benzoyl peroxide. An epi-detected, laser scanning MIP in the ~1700 $cm^{-1}$ fingerprint region was used to measure the skin tissue. Details of the setup can be found in an earlier publication[64]. Peaks of interest include the acidic C=O bond in fatty acid at 1704 $cm^{-1}$, esterified C=O bond in lipid ester at 1742 $cm^{-1}$, and the C=O bond in benzoyl peroxide at 1760 $cm^{-1}$.

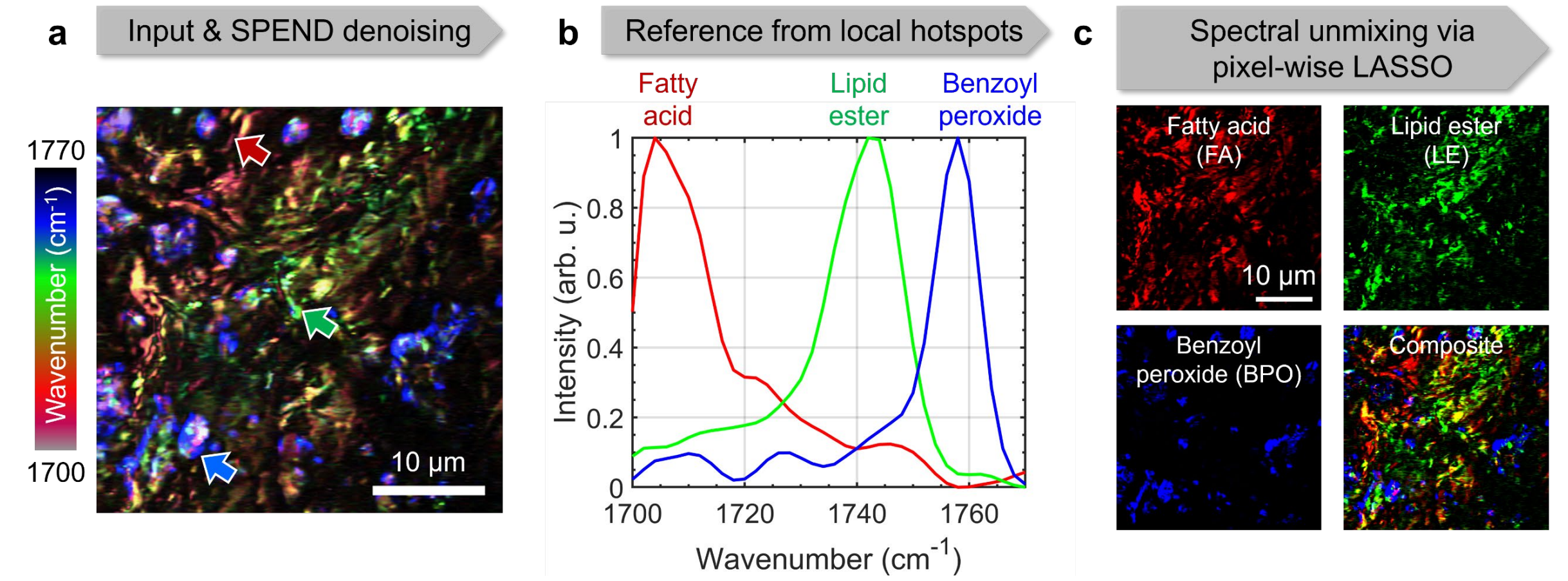

**Figure 9. Example DECIPHER processing workflow for MIP imaging of skin tissue**. (a) Hyperspectral MIP imaging of skin tissue, color-coded by wavenumber. (b) Spectral profiles of fatty acid, lipid ester, and Benzoyl peroxide. (c) Concentration maps after pixel-wise LASSO unmixing.

DECIPHER was used to denoise the raw image via SPEND, identify spectral signatures from the skin tissue via ROI grouping, and decompose the hyperspectral image into concentration maps through pixel-wise LASSO. Key results are shown in **Fig. 9**. In Stage 1, SPEND denoising was applied (**Fig. 9a**). 3 FOVs were used for training, with each FOV augmented 4 times by rotation and flipping. A 4-layer U-Net was trained for denoising with an initial learning rate of 0.0002. Background removal was not implemented due to the water background in the tissue sample. In Stage 3, spectra of fatty acid, lipid ester, and benzoyl peroxide (**Fig. 9b**) were obtained from the hotspots highlighted by the red, green and blue arrows in **Fig. 9a**. These were selected as the basis spectra for 3-component spectral unmixing. In the final step, pixel-wise LASSO unmixing was applied to generate 3 concentration maps (**Fig. 9c**) with sparsity parameter `l = 1e-2`. The total execution time for the demo was ~ 40 min using the Linux desktop specified in the **Materials** section.

# Dataset 4: Fingerprint SRS imaging of Caenorhabditis elegans

Dataset 4 contains a batch of 4 hyperspectral SRS images in the 1600-1700 $cm^{-1}$ fingerprint region to demonstrate batch processing support of DECIPHER. Caenorhabditis elegans were selected as the test subject to study the distribution of protein, cholesterol and fatty acids within individual organelles of the animal. The same SRS system as described in Dataset 1 was used. The tunable pump beam was tuned to 891 nm to excite the specified fingerprint window. Detailed information on sample preparation can be found in the Supplementary Information.

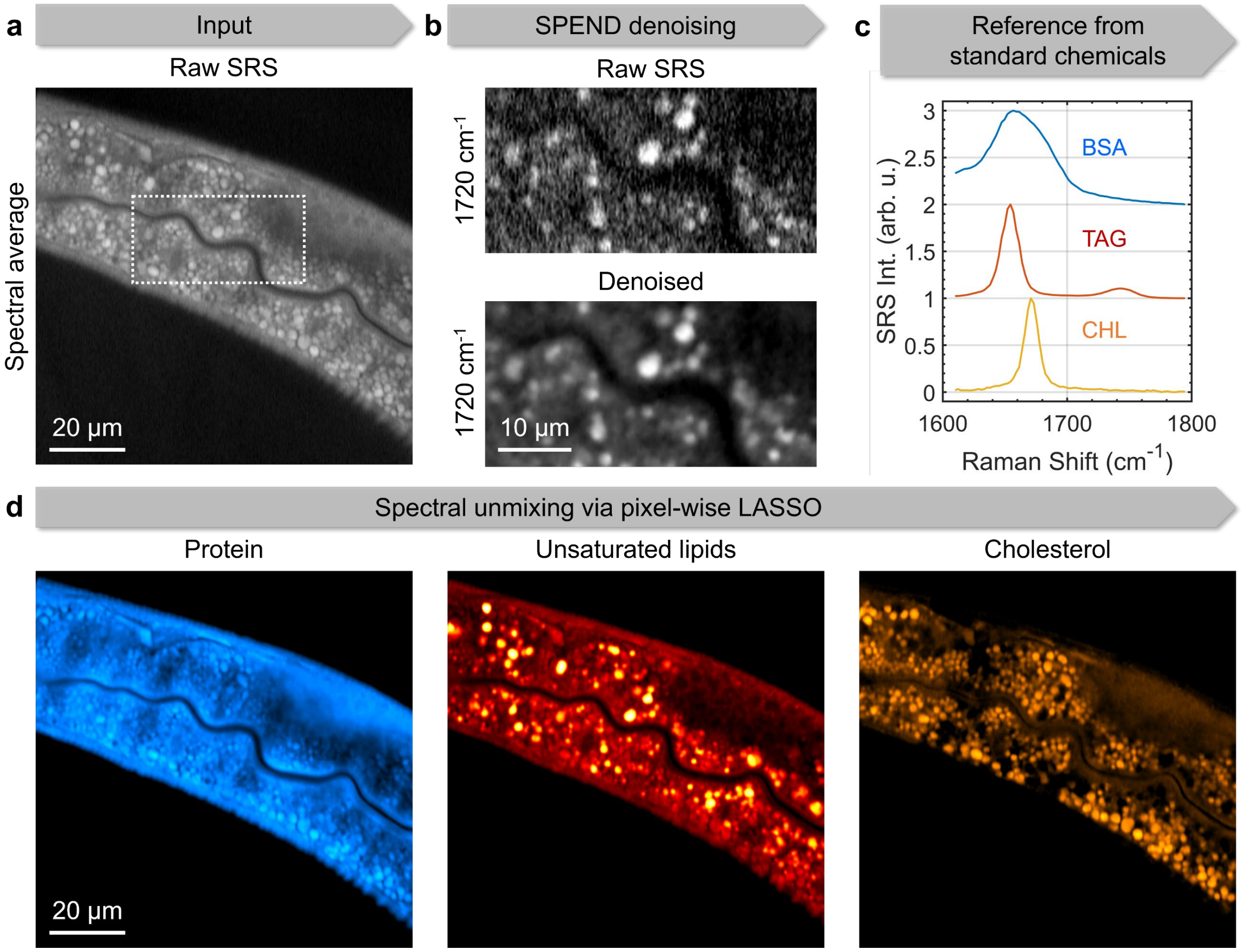

**Figure 10. Example DECIPHER processing workflow for fingerprint SRS imaging of Caenorhabditis elegans**. (a) Raw hyperspectral SRS image (Spectral average shown). Dotted box is zoomed-in and shown in (b). (b) Comparison between the raw and SPEND denoised image at 1720 $cm^{-1}$. (c) SRS spectra of bovine serum albumin (BSA), glycerol trioleate (TAG), and cholesterol (CHL). (d) Spectral unmixing output maps of pixel-wise LASSO.

DECIPHER was used to denoise the image via SPEND, select basis spectra via standard chemicals, and generate concentration maps by pixel-wise LASSO. **Fig. 10a** shows the spectral average of the raw hyperspectral SRS image. In Stage 1, 5 FOVs with data augmentation were used to train the neural network. A 3-layer U-Net was trained with an initial learning rate of 0.0002. A comparison between the raw and denoised images at 1720 $cm^{-1}$ is shown in **Fig. 10b**. In Stage 2, standard samples of BSA, TAG, and CHL were measured to represent protein, unsaturated lipids and cholesterol (**Fig. 10c**). In the final stage, pixel-wise LASSO with `l = 0.05` was used to generate 3 concentration maps (**Fig. 10d**). The total runtime was ~ 45 min for the entire dataset with 4 images.

## Dataset 5: SRS imaging of polymer domain

Dataset 5 demonstrates SRS imaging of polymer mixture domains to highlight the application of DECIPHER and VHI in materials science. A polymer-domain mixture of poly(methyl methacrylate) (PMMA) and polystyrene (PS) was prepared and imaged using the CH-region SRS imaging system described in Dataset 1. Details of sample preparation and imaging conditions are provided in the Supplementary Information.

DECIPHER was used to extract the spectral signatures and unmix concentration maps. Procedures in Stage 1 and Stage 2 were skipped due to sufficiently high SNR and SBR of the raw image. Key results are depicted in **Fig. 11**. The raw hyperspectral SRS image (maximum projection) is shown in **Fig. 11a**, where islands of different polymers are clearly visible. In Stage 3, to obtain reference spectra with high SNR, the dataset was loaded in ImageJ to generate a spectral phasor plot, with the *Threshold* set to 0. Reference spectra of PMMA and PS were acquired by clustering two groups in the phasor plot as shown in **Fig. 11b**. In Stage 4, the hyperspectral image was decomposed into two-channel maps of PS and PMMA using pixel-wise LASSO unmixing (**Fig. 11c**), with the parameter `l = 0.1`. The total execution time was ~ 5 minutes on the Windows desktop computer specified in the **Materials** section.

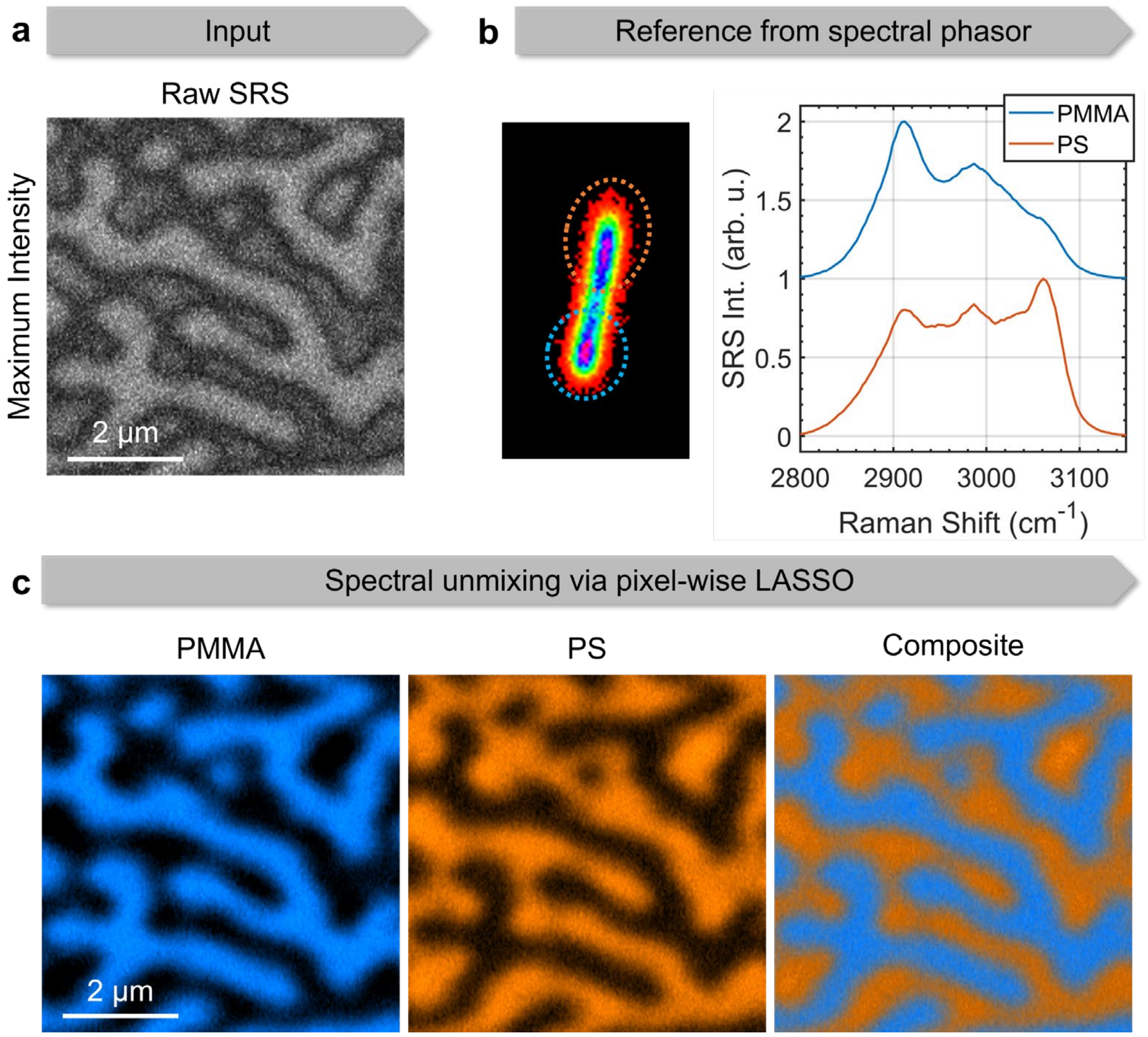

**Figure 11. Example DECIPHER processing workflow for SRS imaging of polymer domain**. (a) Hyperspectral SRS imaging of polymer domain (Maximum projection). (b) Spectral phasor of the raw hyperspectral data and the average spectra from two circled areas. (c) Concentration maps of PS and PMMA domains after pixel-wise LASSO unmixing.

# Acknowledgements

This work was supported by NIH R35GM136223, R01EB032391, R01EB035429, R01CA224275 to J.X.C. and Georgia Tech startup package to H.L.

# Author Information

## Contributions

M.C. conceived and initiated the project. G.D. developed or incorporated SPEND denoising, Gaussian peak fitting, KK phase retrieval, and arPLS fitting. C.V.P.D. contributed experimental Datasets 1 and 4, D.S. contributed experimental Dataset 2, M.L. contributed experimental Dataset 3, L.W. contributed experimental Dataset 5. H.L. developed and implemented pixel-wise LASSO and augmented MCR-LASSO unmixing. J.X.C. and H.L. supervised the study. All authors contributed to the Anticipated Results section. H.L. wrote the manuscript with input from all authors.

# Ethics Declarations

## Competing Interests

The authors declare no competing interests.

# Supplemental Information

# DECIPHER: A Modular Pipeline for Quantifiable Spectral Unmixing in Vibrational Hyperspectral Imaging

## Author Information

Mark Cherepashensky [a,*]
Guangrui Ding [a,*]
Chinmayee Vallabh Prabhu Dessai [b]
Dingcheng Sun [b]
Le Wang [a]
Mingsheng Li [a]
Qing Xia [a]
Ji-Xin Cheng [a,b,#]
Haonan Lin [c,#]

*a - Department of Electrical & Computer Engineering, Boston University, Boston, MA, USA, Photonics Center, Boston University, Boston, MA, USA*
*b - Department of Biomedical Engineering, Boston University, Boston, MA, USA*
*c - The Wallace H. Coulter Department of Biomedical Engineering, Georgia Institute of Technology & Emory University, Atlanta, GA, USA*
** - Co-first Authors*
[#] *- Corresponding Authors*

# Supplemental Notes

## 1. Details of the pixel-wise LASSO algorithm

Mathematical expression of the pixel-wise LASSO algorithm is described below. We define the dimensions of the hyperspectral image as $N_x$, $N_y$ and $N_z$ and the number of species as $K$, the spectral unmixing problem can be written as:

$$D = CS + E, \tag{1}$$

where $D \in \mathbb{R}^{N_x N_y \times N_\lambda}$ is the raw data matrix arranged in a raster manner, $S \in \mathbb{R}^{K \times N_\lambda}$ is the collection of basis spectra for the target species, $C \in \mathbb{R}^{N_x N_y \times K}$ contains the concentration maps for all the species, and $E \in \mathbb{R}^{N_x N_y \times N_\lambda}$ is the fitting residual which is consisted of the fitting error and measurement noise.

Given the basis spectra $S$ and the raw data $D$, the task of spectral unmixing is simplified to finding the concentrations at each spatial position. We introduce a L1 norm chemical sparsity constraint to the local concentration vector at each pixel $C_i \in \mathbb{R}^{N_\lambda}, i = 1, \ldots, N_x N_y$, to encourage that at each pixel, only few components have dominant contributions. Our sparsity assumption is based on observation that, for spatially heterogeneous and compartmentalized systems (e.g., cells and tissues), within each diffraction-limited pixel only a limited subset of components from the full list of spectral endmembers contributes significantly to the measured signal. In other words, the concentration vector at each pixel is sparse (i.e., for all pixels $i \in \{1, \ldots, N_x N_y\}$, the vector $C_i = [C_{i,1}, C_{i,2}, \ldots, C_{i,K}]$ is sparse, where $C_{i,K}$ denotes the concentration value for component $k$ at pixel $i$). To clarify, this assumption does not require any endmember concentration channel to be spatially sparse across the image (i.e., the vector $[C_{1,k}, C_{2,k}, \ldots, C_{N_x N_y,k}]$ is not assumed to be sparse for $k \in \{1, \ldots, K\}$).

C is solved by the following least absolute shrinkage and selection operator (LASSO) optimization in a pixel-wise manner:

$$\hat{C}_i = \arg\min_{C_i} \{\frac{1}{2} \|D(i,:) - C_i S\|^2 + \beta \|C_i\|_1\}, \tag{2}$$

where $i$ represents pixel number, $\hat{C}_i \in \mathbb{R}^K$ is the concentration vector for all components at pixel $i$, and $\beta$ controls the level of sparsity at each pixel to ensure suppression of channel cross talks while avoiding over-suppression that leads to all zeros. The value of $\beta$ is fixed across all images to ensure outputs can be quantitatively compared.

## 2. Details of the augmented MCR LASSO algorithm

Augmented MCR LASSO is developed to decompose the hyperspectral image into the multiplication of two lower-dimensional data matrices, including the spectra of target species and corresponding concentration maps. Different from the standard LASSO algorithm, augmented MCR LASSO does not fix the spectra of target species. Instead, it fine tunes the spectra on-the-fly in case the initial reference spectra are suboptimal and lead to systematic residuals. The algorithm shares a similar framework to MCR, in which both the basis spectra and concentrations are updated through alternating least squares. The difference lies in the addition of regularization or augmentation in each update. For the concentration update, L1 norm sparsity is added to the concentration vector at each pixel, while for the basis spectra update, replicates of the initial spectra are added to stabilize the spectral update. Below is a detailed description of the algorithm and formulation.

Mathematically, we define the dimensions of the hyperspectral image as $N_x$, $N_y$ and $N_z$ and the number of species as $K$, the spectral unmixing problem can be written as:

$$D = CS + E, \tag{3}$$

where $D \in \mathbb{R}^{N_x N_y \times N_\lambda}$ is the raw data matrix arranged in a raster manner, $S \in \mathbb{R}^{K \times N_\lambda}$ is the collection of spectral reference for the target species, $C \in \mathbb{R}^{N_x N_y \times K}$ contains the concentration maps for all the species, and $E \in \mathbb{R}^{N_x N_y \times N_\lambda}$ is the fitting residual which is consisted of the fitting error and measurement noise. Given the initial estimate of the spectral reference $S^0$ and the raw data $D$, the task is to jointly estimate $C$ and $S$ to fit the raw data with minimal error.

Prior to solving the two variables, we modify the raw data matrix by adding $n$ replicates of the input spectral reference to generate a new data matrix $D' \in \mathbb{R}^{(N_x N_y + nK) \times N_\lambda}$:

$$D' = D + nS^0. \tag{4}$$

The goal of data augmentation is to balance the goodness of fit for the raw data and the level of deviation from the initial spectral reference. Insufficient or no data augmentation could result in physically unexplainable spectral profiles, while overemphasizing on augmentation could increase the fitting error. Users can adjust the level of augmentation by adjusting $n$ in Equation 4.

Next, we use alternating least squares optimization to solve for the two variables iteratively. This strategy ensures the convergence of the algorithm and gives the freedom to add tailored regularizations for each variable. In the $j_{th}$ iteration, the algorithm includes the following steps:

1. Fix $S = \hat{S}^{j-1}$ as the resulting spectra from the previous iteration, update $\hat{C}^j$ via pixel-wise LASSO. For the $i_{th}$ pixel, update as follows:

$$\hat{C}_i^j = \arg\min_{C_i^j} \{\frac{1}{2} \left\| D'(i,:) - C_i^j S \right\|^2 + \beta \left\| C_i^j \right\|_1 \}, \tag{5}$$

where $i$ is the pixel number, $\hat{C}_i^j \in \mathbb{R}^K$ contains the concentrations for all species at the pixel, and $\beta$ regulates the level of sparsity at each pixel to suppress channel cross talks.

2. Fix $C = \hat{C}^j$ as the concentration map from step 1 in the iteration, update $\hat{S}^j$ with least squares fitting:

$$\hat{S}^j = \arg\min_{\hat{S}} \{ \frac{1}{2} \| D' - CS \|^2 \}. \tag{6}$$

3. Calculate error $E^j = D' - C^j S^j$. Repeat until convergence or reaching the preset maximum number of iterations.

## 3. Batch processing procedures for spectral unmixing

We provide scripts for pixel-wise LASSO spectral unmixing of a batch of samples. Open the MATLAB script `main_LASSO_Batch.py` or the Python script `main_LASSO_batch.py`. Execute the workflow section-by-section. The default parameters in the scripts are intended for Dataset 4, which includes a number of fingerprint hyperspectral SRS images.

1) **Section 1: Load basis spectra for spectral unmixing**. **TIMING ~ 2 min.** Using standard samples, calibrate the spectral window with two documented peaks at wavenumbers `r1` and `r2`. Identify the corresponding spectral frames as `f1` and `f2`, and set the total number of spectral frames as `Nz`. Next, specify the data directory in `datadir`, place the CSV files containing the basis spectra in this directory, and define their names in the `components` variable. Run this section to store the calibrated spectral axis in `Wn` and the basis spectra for unmixing in `ref`. Save the background profile in the same data folder `datadir`. Specify the background filename in `bgfilename`.
2) **Section 2: Load hyperspectral image**. **TIMING ~ 1 min.** Place the hyperspectral image, either as a 2D TXT montage or 3D TIF image stack, in the data directory saved in `imgdir`. Specify `filetype`, then run the section to get a list of images for processing.
3) **Section 3**: **Run pixel-wise LASSO for all images**. **TIMING ~ 5 min for each image.** Set the sparsity values in variable `l`. Set variables `a` and `iter` to control the convergence behavior. Run this section to obtain the concentration maps, `C`, and residual hyperspectral image, `y_res`. The concentration maps and residual image are saved as TXT images in the output file path in `opt_filepath`.

## 4. Dataset 1 sample preparation and experimental conditions

U87 cells were purchased from the American Type Culture Collection. Cells were authenticated and tested negative for mycoplasma. Cells were cultured in Eagle’s minimum essential medium supplemented with 10% FBS and P/S (100 U/ml), and were maintained in a humidified incubator with a 5% $CO_2$ supply at 37°C. To prepare for imaging, the cells were cultured in 35-mm glass bottom dishes overnight and then fixed with 10% formalin after a wash with 1X PBS. The fixed cells were then washed with 1X PBS and covered in fresh 1X PBS.

A lab-built hyperspectral SRS was used for the imaging experiment. The system used a femtosecond dual-output laser (Insight DeepSee+, Spectral Physics) with a tunable laser and a fixed 1040 nm laser. The pump beam was set to 800 nm for imaging at the CH window (2800 to 3500 $cm^{-1}$). The stokes beam was modulated at 2.5 MHz by an acousto-optic modulator (AOM, Isomet). A total of 5 glass rods (SF57, Schott), each having 15-cm length, were used to linearly chirp the two beams. An additional rod was placed on the Stokes path to achieve parallel chirping. The combined beams were send to a lab-built galvo scanning system and were focused onto the sample using a 60X water immersion objective (NA = 1.2, UPlanApo/IR, Olympus). The stimulated Raman loss signal was forward-collected by an oil-immersion condenser (NA = 1.4, U-AAC, Olympus), filtered by a 980 nm short pass filter (Semrock), and measured by a lab-built photodiode detector with a resonant circuit. The powers of the pump and Stokes before the galvo mirror were 30 mW and 200 mW, respectively. To obtain hyperspectral SRS, a motorized linear stage on the pump path was used to adjust the optical path length difference between the two beams and consequently changed the Raman shift as detailed in the spectral focusing scheme. The pixel dwell time was set to 10 µs. Each image was set to 400 × 400 pixels with 200 nm pixel size. Each image contained 100 frames with a step size of 2.35 $cm^{-1}$ per frame to cover the ~ 200 $cm^{-1}$ CH window.

## 5. Dataset 2 sample preparation and experimental conditions

OVCAR5 cells were a generous gift from the Daniela Matei Lab at Northwestern University. Cells were authenticated and tested negative for mycoplasma. Both the cell lines were cultured in RPMI 1640 medium supplemented with 10% FBS, 2mM L-glutamine, and 1X penicillin/streptomycin. To prepare for imaging, the cells were cultured in glass bottom dishes overnight and then fixed with 10% formalin after a wash with 1X PBS. The fixed cells were then washed with 1X PBS and covered in fresh 1X PBS.

We acquired hyperspectral CARS imaging data using the same lab-built SRS system described in Dataset 1, with several modifications optimized for CARS measurements. The AOM on the Stokes was switched off since CARS does not require modulation-demodulation to extract the signal. The detector was changed to a photomultiplier tube (PMT, H7422-50, Hamamatsu) with a bandpass filter (Semrock). The powers of the pump and Stokes before the galvo mirror were 30 mW and 200 mW, respectively. The pixel dwell time was set to 10 µs. Each image was set to 400 × 400 pixels with 200 nm pixel size. The hyperspectral image stack contained 100 frames with a step size of 2.35 $cm^{-1}$ per frame to cover the ~ 200 $cm^{-1}$ CH window.

## 6. Dataset 4 sample preparation and experimental conditions

The *C. elegans* (daf-2) samples were obtained from the Caenorhabditis Genetics Center at the University of Minnesota. The worms were cultured on nematode growth medium (NGM) plates, inoculated with *E. coli* OP50, and maintained at a temperature of 20°C for 2 days. For the SRS imaging experiments, the samples were removed from the NGM plates and transferred to a glass-bottom dish. The samples were rinsed with PBS and fixed overnight in 10% formalin. Prior to imaging, the worms underwent multiple washes with D2O PBS and were ultimately immersed in D2O PBS for SRS measurement.

The hyperspectral SRS dataset was captured by the same system as described in the supplemental note for Dataset 1. To capture the ~ 1600 ± 100 cm-1 fingerprint region, we adjusted the pump wavelength to 890 nm. The powers measured before the galvo mirror were 30 mW for the pump and 200 nW for the Stokes. The same objective and detector described in the supplemental note for Dataset 1 were used to measure the SRS signals. Standard samples of bovine serum albumin (BSA), glycerol trioleate, and cholesterol were purchased from Sigma-Aldrich.

## 7. Dataset 5 sample preparation and experimental conditions

A polymer stock solution was prepared by dissolving 51.4 mg of Polystyrene (PS, Sigma-Aldrich) and 15.4 mg of Poly(methyl methacrylate) (PMMA, Sigma-Aldrich) in 2 mL of toluene and allowing the mixture to settle. To examine the phase-separation behavior of the PS–PMMA blend, a 130 μm coverslip was cleaned with acetone and isopropanol and dried with nitrogen. A 40 μL portion of the solution was then deposited onto the coverslip and spin-coated using a Headway Research CB-15 & PWM32 spinner at 500 rpm for 10 s, followed by 1000 rpm for 50 s.

Hyperspectral SRS was obtained by the lab-built system as detailed in previous notes. Pump was tuned to 800 nm for CH window imaging. Powers before the galvo scanner were 30 mW for pump and 50 mW for Stokes. The same 1.2 NA, 60X objective, condenser, and photodiode detector were used for imaging and signal collection. Pixel dwell time was 10 μs, pixel size was 30 nm with a total of 200×200 pixels in each image. A total of 120 frames were captured in the hyperspectral image with a step size of 2.35 $cm^{-1}$ per frame.

**Supplemental Table 1. Glossary of key terminologies.**

| Term | Meaning |
| --- | --- |
| DECIPHER | *Denoising Elements, Clearing Interference, and Processing Hyperspectral Endmembers for Research* |
| VHI | Vibrational Hyperspectral Image that records a spectrum at every pixel (3D data cube: x–y–wavenumber) based on molecular vibrational contrast |
| SRS | Stimulated Raman Scattering |
| CARS | Coherent Anti-Stokes Raman Scattering |
| MIP | Mid-Infrared Photothermal |
| SNR | Signal-to-noise ratio |
| SBR | Signal-to-background ratio |
| Non-i.i.d. noise | Noise that is not independent & identically distributed |
| NRB | Non-resonant background. In CARS, contribution from the real part of $\chi^{(3)}$ that distorts Raman line shapes |
| BM4D | Block-matching and 4D collaborative filtering denoiser (patch-based statistical method) |
| SPEND | Self-permutation Noise2Noise Denoiser (self-supervised deep learning denoising method) |
| Self-supervised denoising | Training denoisers without clean ground truth (using data transformations or paired noisy views) |
| Basis spectrum | Spectrum representing a target chemical/species/endmember |
| Endmember | A “pure” component spectrum that can linearly combine to represent mixed spectra |
| ROI | Region of interest |
| Spectral phasor | Dimensionality reduction that maps spectra to a 2D phasor space (Fourier-based) |
| PCA | Principal component analysis |
| Raster unfolding | Reshaping a 3D cube into a 2D matrix D (total pixels × spectral frames) |
| D | Data matrix |
| S | Basis spectra matrix |
| C | Concentration matrix |
| LASSO | L1-regularized regression promoting sparse coefficients |
| Pixel-wise LASSO | Applying LASSO independently at each pixel spectrum for spectral unmixing |

| Term | Meaning |
| --- | --- |
| Chemical sparsity | Assumption that at each pixel in D, only a few components in S have major contribution |
| $\lambda$ (lambda) | Regularization strength in LASSO |
| MCR | Multivariate curve resolution |
| NMF | Non-negative matrix factorization |
| ALS | Alternating least squares optimization |
| Augmented MCR-LASSO | MCR framework with LASSO-like sparsity constraint during concentration update, plus data augmentation during spectral updates to stabilize basis spectra estimation |
| KK / Kramers–Kronig transform | Mathematical relation connecting real and imaginary parts of response; used for phase retrieval |
| arPLS | Asymmetric reweighted penalized least squares baseline correction |

**Supplemental Table 2. Summary of example datasets available in the protocol.**

| | Modality | Sample | Step 1 | Step 2 | Step 3 | Step 4 |
| --- | --- | --- | --- | --- | --- | --- |
| **Dataset 1** | CH SRS | U87 cells | Drift correction & BM4D | Linear subtraction | Standard chemicals | MCR-LASSO |
| **Dataset 2** | CH CARS | OVCAR5 cells | SPEND | KK | Organellar content | MCR-LASSO |
| **Dataset 3** | Fingerprint scanning MIP | Skin tissue | SPEND | N/A | Chemical hotspots | LASSO |
| **Dataset 4** | Fingerprint SRS | *C. elegans* | SPEND | Linear subtraction | Standard chemicals | LASSO |
| **Dataset 5** | CH SRS | Polymer domains | N/A | N/A | Spectral phasor | LASSO |

# Supplemental Table 3. Possible warning signs for ADMM convergence.

| Observation | Interpretation |
| --- | --- |
| **`residualC` remains high** | concentration maps are still changing; solution has not stabilized |
| **`residualvhat` remains high** | non-negativity projection is still changing strongly |
| **`residualu` remains high or oscillates** | ADMM constraint consistency is unstable |
| **all residuals plateau at high values** | possible model mismatch, poor normalization, spectral collinearity, or inappropriate lambda / ADMM parameter |
| **residuals decrease but spectral residual map is structured** | solver converged, but the spectral model may be incomplete or incorrect |

# Supplemental Figures

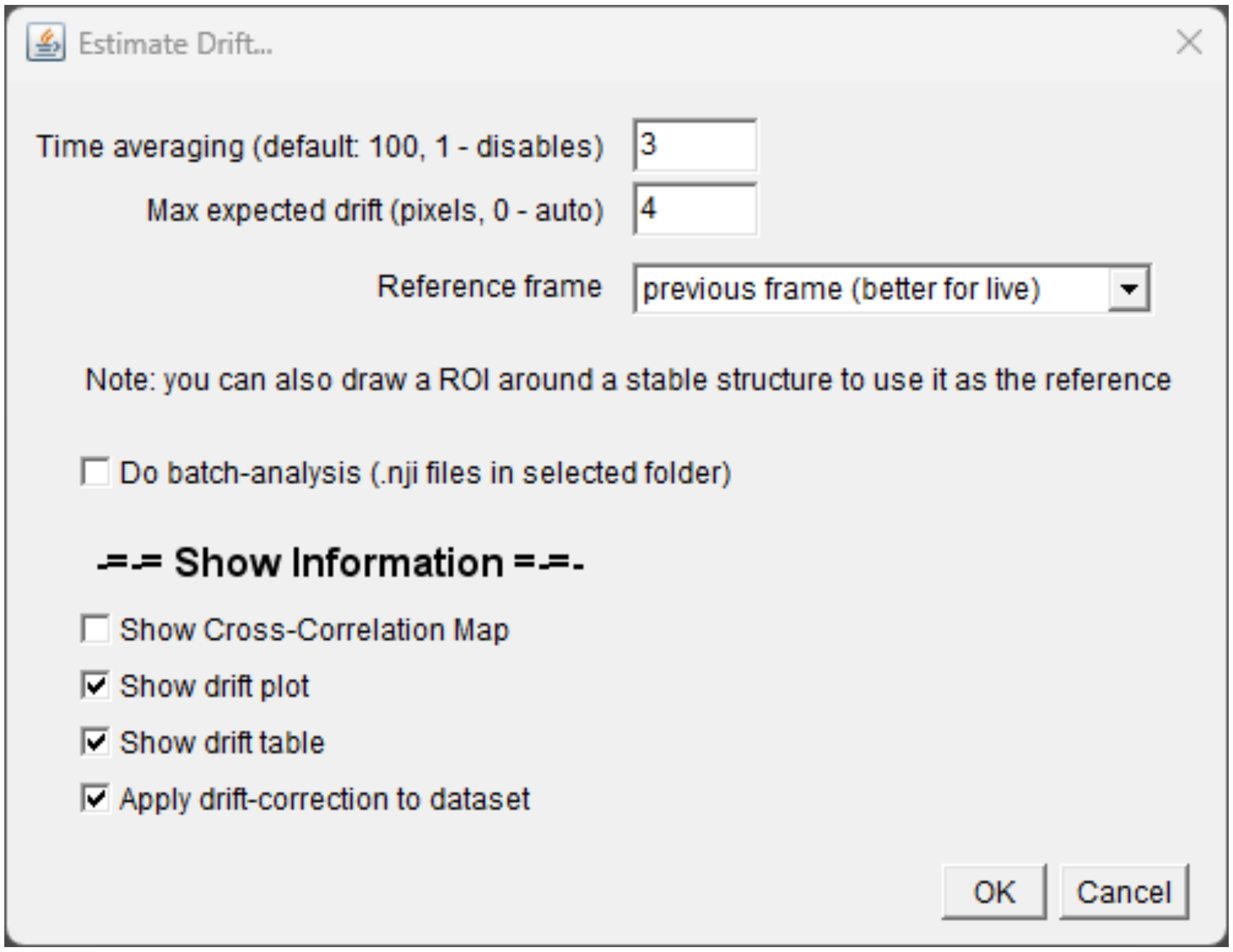

**Supplemental Figure 1.** Parameters for drift correction of Example Dataset 1 using Fast4DReg in Fiji.

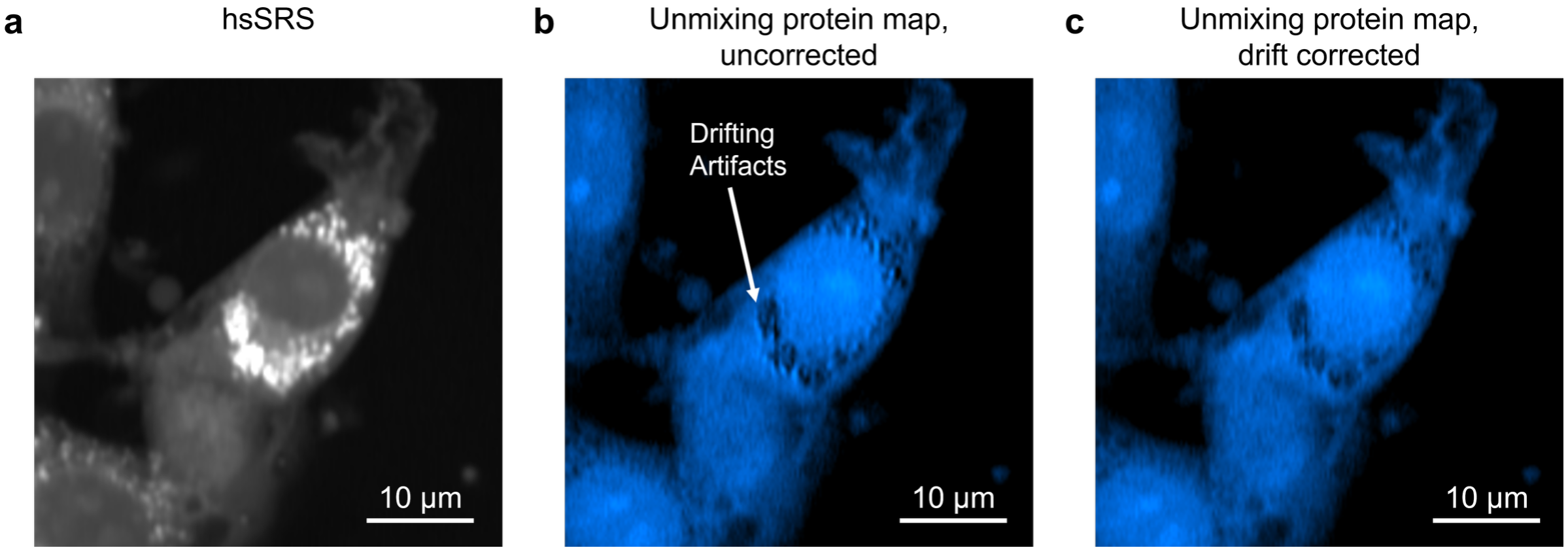

**Supplemental Figure 2.** Example of spectral unmixing artifacts caused by drifting. (a) Raw hyperspectral SRS (hsSRS) image of U87 cancer cells in the CH region. (b) Spectral unmixing protein map using uncorrected SRS image. Arrow points at the drifting artifacts. (c) Spectral mixing protein map using intensity corrected SRS.

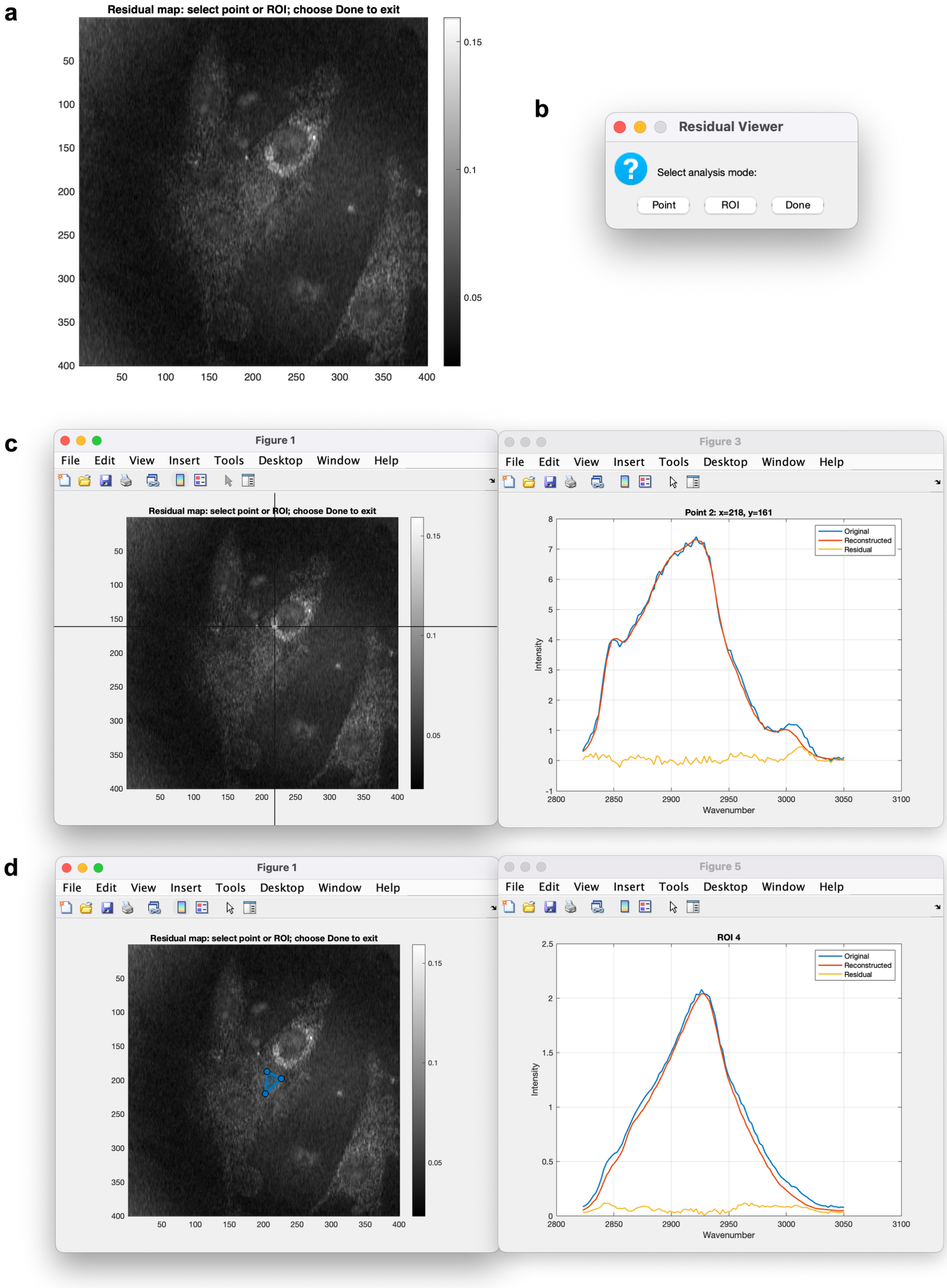

**Supplemental Figure 3.** Screenshot of interactive fitting residual viewer for Dataset 1 using augmented MCR LASSO. (a) Spectral average of the hyperspectral fitting residual image. (b) Dialogue box for choosing a point or a region of interest (ROI) in the residual image in (a) to plot the original, reconstructed, and residual spectra. (c) Example of point selection in the residual image and the corresponding spectral data. (d) Example of ROI selection in the residual image and the corresponding spectral data.